\documentclass[PAPER, atlasdraft=false, cernpreprint, USenglish, texmf, orcidlogo]{atlasdoc}
\usepackage{atlaspackage}
\usepackage{multirow}
\usepackage{atlasbiblatex}

\usepackage{atlascontribute}

\usepackage{atlasphysics}
\graphicspath{{logos/}{figures/}}

\usepackage{ANA-HMBS-2024-48-PAPER-defs}
\usepackage{siunitx}
\usepackage[figuresright]{rotating}
\usepackage{multirow}
\usepackage{placeins}
\usepackage{float}
\usepackage{makecell}
\usepackage{tabularx}
\usepackage{adjustbox}
\usepackage{placeins}
\usepackage{etoolbox}
\AtlasTitle{Search for heavy Higgs bosons decaying into a pair of tau leptons using 192~fb$^{-1}$ of $pp$ collision data with the ATLAS detector}

\AtlasAbstract{%
A search for heavy neutral Higgs bosons with masses between 200~GeV and 3000~GeV is performed using proton--proton collision data recorded by the ATLAS detector at the Large Hadron Collider.  The data correspond to integrated luminosities of  140~fb$^{-1}$ at a center-of-mass energy of  $\sqrt{s}=$13~TeV and  52~fb$^{-1}$ at  $\sqrt{s}=$13.6~TeV. The heavy Higgs bosons are assumed to be produced either through gluon--gluon fusion or in association with $b$-quarks, and to decay into a $\tau^{+}\tau^{-}$ pair, with at least one $\tau$-lepton decaying hadronically. No significant excess over the Standard Model background expectation is observed.
Upper limits at 95\% confidence level are set on the production cross section times branching fraction for a narrow-width spin-0 resonance for gluon--gluon fusion and $b$-associated production.
The data are combined for an interpretation in the $M_{h}^{125}$ scenario of the Minimal Supersymmetric Standard Model. Values of $\tan\beta>8$ ($>19$) are excluded at the 95\% confidence level for neutral
Higgs boson masses of $1.0$ ($1.5$)~TeV.

}

\AtlasRefCode{HMBS-2024-48}

\PreprintIdNumber{CERN-EP-2026-308}

\AtlasDate{\today}

\AtlasJournal{Phys.\ Rev.\ D}
\hypersetup{pdftitle={ATLAS document},pdfauthor={The ATLAS Collaboration}}

\begin{document}

\maketitle

\tableofcontents

%
%

%
\section{Introduction}
\label{sec:intro}

The discovery of a Higgs boson by the ATLAS and CMS collaborations and the subsequent measurements of its properties established the mechanism of electroweak symmetry breaking as a central component of the Standard Model (SM)~\cite{HIGG-2012-27,CMS-HIG-12-028,HIGG-2021-23,CMS-HIG-22-001}.
The measured properties of the particle with a mass of approximately 125~\GeV{} are consistent with those predicted for the SM Higgs boson.
Nevertheless, the SM does not explain several observed phenomena and leaves important theoretical questions unresolved, including the nature of dark matter and the stability of the Higgs-boson mass against radiative corrections~\cite{ParticleDataGroup:2026}.

The Minimal Supersymmetric Standard Model (MSSM)~\cite{Fayet:1976et,Fayet:1977yc,Farrar:1978xj,Fayet:1979sa,Dimopoulos:1981zb} is a theoretically appealing extension of the SM based on supersymmetry (SUSY) that can address the hierarchy problem, improve gauge-coupling unification, and provide a viable dark-matter candidate under suitable assumptions. Its Higgs sector contains two complex scalar doublets with opposite hypercharge: one doublet couples only to up-type quarks, while the other couples only to down-type quarks and charged leptons. Such extensions of the Higgs sector predict additional Higgs bosons~\cite{Djouadi:2005gj,Branco:2011iw}.
If $CP$ symmetry is conserved, electroweak symmetry breaking gives rise to five physical Higgs bosons: two neutral $CP$-even states, $h$ and $H$, one neutral $CP$-odd state, $A$, and a pair of charged states, $H^{\pm}$.
In the benchmark scenarios most commonly used for searches for heavy neutral Higgs bosons, the lighter $CP$-even state $h$ is identified with the Higgs boson observed at the LHC\@.
At tree level, the MSSM Higgs sector can be described by two parameters, conventionally chosen as the mass of the $CP$-odd Higgs boson, $m_A$, and the ratio of the vacuum expectation values of the two Higgs doublets, $\tanbeta = \frac{v_{u}}{v_{d}}$, where $v_{u}$ ($v_{d}$) is the vacuum expectation value of the doublet that couples to up-type (down-type) fermions.
Radiative corrections introduce a dependence on additional supersymmetric parameters. Choices of these parameters define benchmark scenarios used to interpret experimental searches.
The \mhsc{} scenario~\cite{Bahl:2018zmf}, in which the superpartners are comparatively heavy and $m_{h}$ is close to 125~\GeV{}, serves as a principal benchmark for this search.

\begin{figure}[tbhp]
\centering
\subfloat[]{
\includegraphics[width=0.32\textwidth]{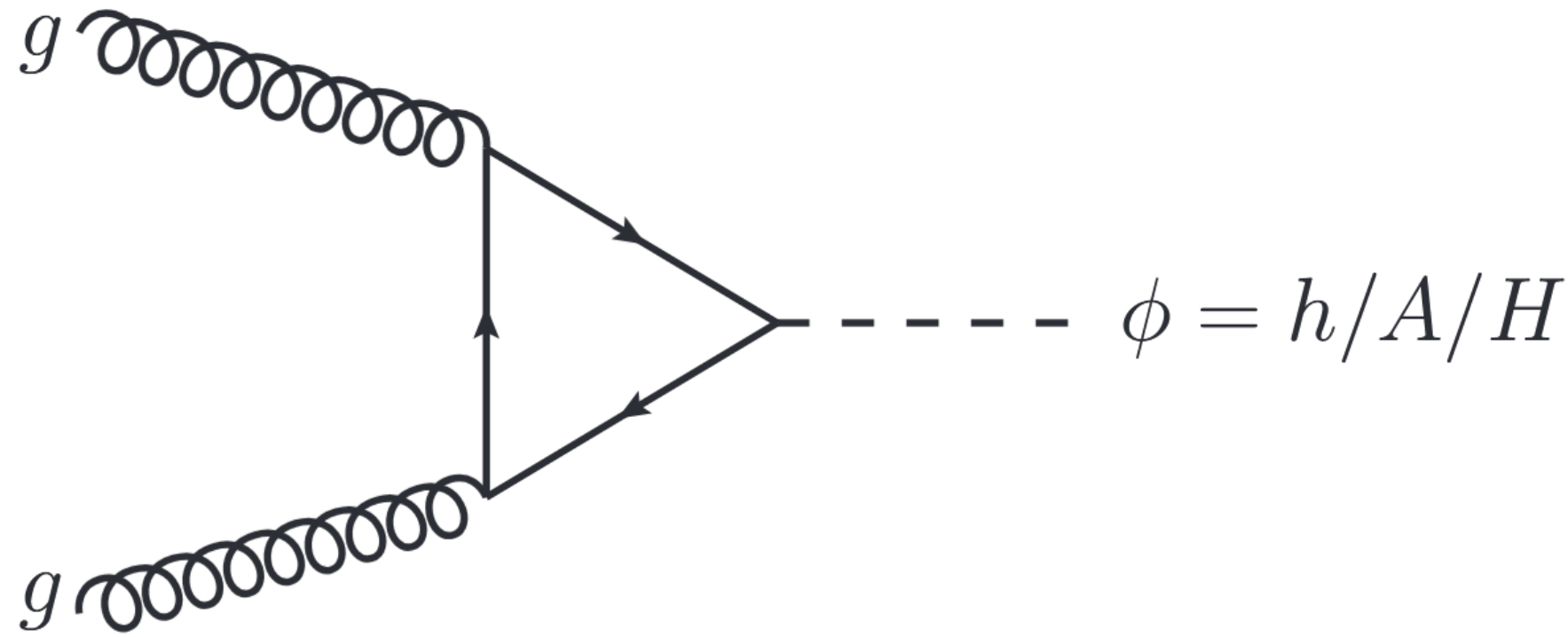}
\label{fig:diagram_gluon-fusion}}
\hfill
\subfloat[]{
\includegraphics[width=0.32\textwidth]{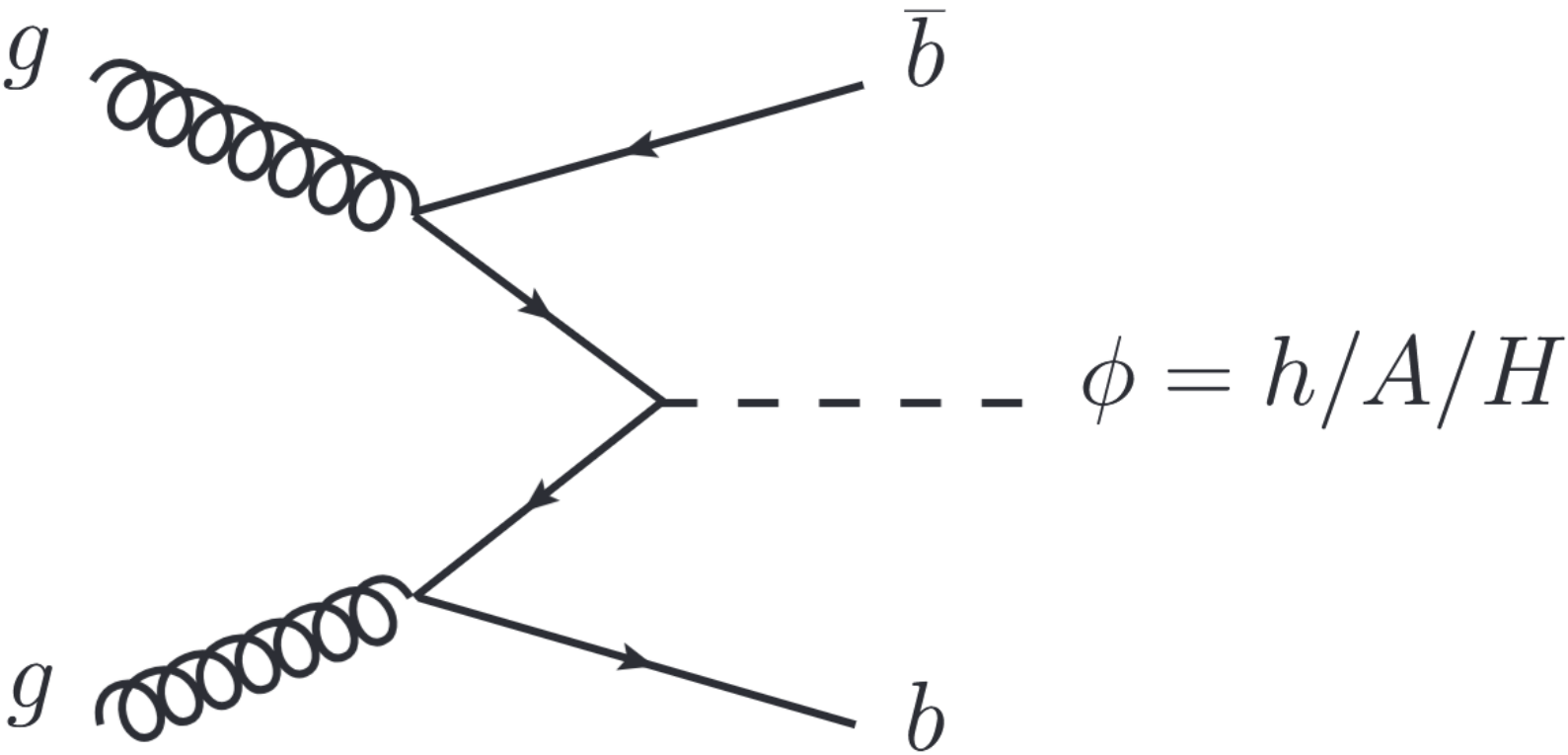}
\label{fig:diagram_bbA_four_flavor}}
\hfill
\subfloat[]{
\includegraphics[width=0.32\textwidth]{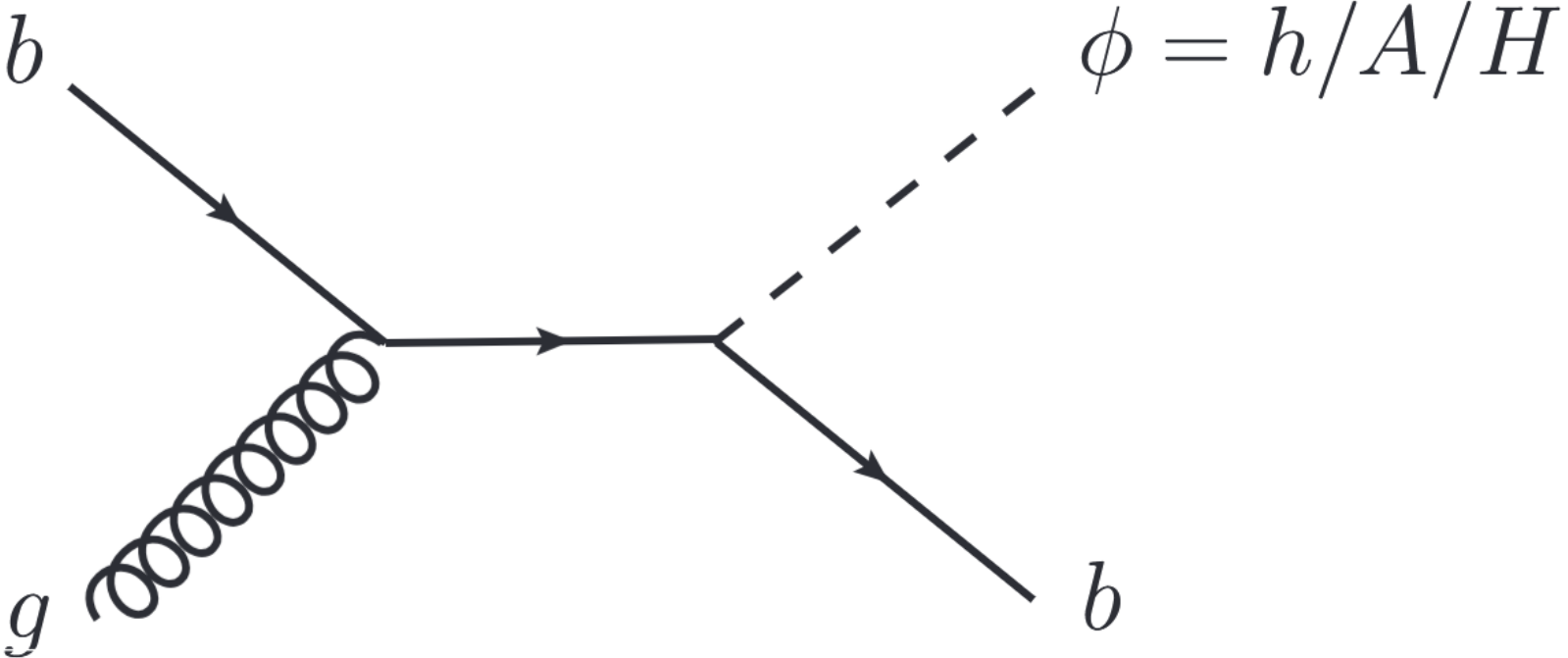}
\label{fig:diagram_bbA_five_flavor}}
\caption{Representative leading-order Feynman diagrams for the production of a neutral MSSM Higgs boson through (a) ggF and $bbA/H$ production in the (b) four- and (c) five-flavor schemes.}
\label{fig:production_diagram}
\end{figure}

The dominant production mechanisms for the heavy neutral MSSM Higgs bosons at the LHC are gluon--gluon fusion (ggF) and production in association with $b$-quarks ($bbA/H$),\footnote{Throughout this document the inclusion of charge-conjugate modes is implied.} illustrated in Figure~\ref{fig:production_diagram}. The $bbA/H$ production diagrams illustrate the four-flavor scheme, in which $b$-quarks are not considered as initial-state partons, and the five-flavor scheme.
For large values of \tanbeta, the couplings of the heavy neutral Higgs bosons to down-type fermions are enhanced relative to those of an SM Higgs boson of the same mass.
This enhancement increases both the $bbA/H$ production rate and the branching fractions into $b$-quark and $\tau$-lepton pairs.
The $H/A\to\tau\tau$ decay mode therefore provides high sensitivity over a broad region of the MSSM parameter space.
In the benchmark interpretations, the contributions from the $H$ and $A$ bosons are both included; over the parameter space relevant to this search, the two states are nearly mass-degenerate, with a mass difference smaller than the experimental mass resolution.

Searches for additional neutral Higgs bosons decaying into $\tau$-lepton or $b$-quark pairs have been performed at LEP~\cite{LEPLimits}, the Tevatron~\cite{TevatronLimits2,TevatronLimits3}, and the LHC~\cite{HDBS-2018-46,CMS-HIG-21-001,LHCbHtautau,HIGG-2016-32,CMS-SUS-24-001}.
The previous ATLAS search in the $\tau\tau$ final state used the full Run-2 data set and set limits on the production cross section times branching fraction for a narrow-width~\footnote{The resonance is assumed to be narrow, meaning that its intrinsic width is
negligible compared with the experimental resolution, such that the shape of the signal distribution is determined by
the detector resolution and by the undetected neutrinos from the $\tau$-lepton
decays rather than by the width of the resonance.} neutral spin-0 resonance in the range of 240--\SI{1.2}{fb} (230--\SI{1.0}{fb}) for ggF ($b$-associated) production of scalar bosons with masses of 0.2--\SI{2.5}{\TeV}~\cite{HDBS-2018-46}.
Additionally, the analysis set limits on parameters of the MSSM \mhsc{} benchmark scenario.
A corresponding search using the full Run-2 data set was also performed by the CMS Collaboration~\cite{CMS-HIG-21-001}.

The search presented here targets heavy neutral Higgs bosons decaying into a pair of $\tau$-leptons using proton--proton collision data recorded with the ATLAS detector during Run~2 and Run~3 of the LHC.
Two final states are considered: the \lephad{} channel, in which one $\tau$-lepton decays into an electron or muon and neutrinos and the other decays into hadrons and a neutrino, and the \hadhad{} channel, in which both $\tau$-leptons decay hadronically.
These channels account for approximately 46\% and 42\% of the $\tau\tau$ decays, respectively.
The fully leptonic final state is not considered because of its lower expected sensitivity~\cite{HIGG-2012-11}.
In each channel, events are divided into $b$-tag and $b$-veto categories according to whether they contain a jet identified as originating from a $b$-hadron, to enhance the sensitivity to the  $bbA/H$ and ggF production modes, respectively.
The results are presented as upper limits on the production cross section times the branching fraction into $\tau$-lepton pairs for a narrow-width spin-0 resonance and are interpreted in MSSM benchmark scenarios.
Compared with the previous ATLAS result~\cite{HDBS-2018-46}, the present search benefits from the addition of the Run~3 data collected in 2022 and 2023, and from improved reconstruction and identification algorithms.

The paper is organised as follows.
Section~\ref{sec:atlasdet} describes the ATLAS detector, and Section~\ref{sec:samples} summarizes the data and simulated event samples.
The object reconstruction is presented in Section~\ref{sec:objectreco}, while the event selection is described in Section~\ref{sec:selection}, followed by the background-estimation methods in Section~\ref{sec:backgrounds}.
The systematic uncertainties considered in the analysis are presented in Section~\ref{sec:systematics}. The statistical analysis and results are discussed in Section~\ref{sec:results}, and the conclusions are given in Section~\ref{sec:conclusions}.


\section{ATLAS detector}
\label{sec:atlasdet}

The ATLAS detector~\cite{PERF-2007-01,GENR-2019-02} at the LHC covers nearly the entire solid angle around the collision point.\footnote{ATLAS uses a right-handed coordinate system with its origin at the nominal interaction point (IP)
in the center of the detector and the \(z\)-axis along the beam pipe.
The \(x\)-axis points from the IP to the center of the LHC ring,
and the \(y\)-axis points upwards.
Polar coordinates \((r,\phi)\) are used in the transverse plane,
\(\phi\) being the azimuthal angle around the \(z\)-axis.
The pseudorapidity is defined in terms of the polar angle \(\theta\) as \(\eta = -\ln \tan(\theta/2)\) and is equal to the rapidity
$ y = \frac{1}{2} \ln \left( \frac{E + p_z}{E - p_z} \right) $ in the relativistic limit.
Angular distance is measured in units of \(\Delta R \equiv \sqrt{(\Delta y)^{2} + (\Delta\phi)^{2}}\).}
It consists of an inner tracking detector surrounded by a thin superconducting solenoid, electromagnetic and hadronic calorimeters,
and a muon spectrometer incorporating three large superconducting air-core toroidal magnets.

The inner-detector system is immersed in a \qty{2}{\tesla} axial magnetic field
and provides charged-particle tracking in the range \(|\eta| < 2.5\).
The high-granularity silicon pixel detector covers the vertex region and typically provides four space-point measurements per track,
the first hit generally being in the insertable B-layer.
It is followed by the SemiConductor Tracker, which usually provides eight space-point measurements per track.
These silicon detectors are complemented by the transition radiation tracker (TRT),
which enables radially extended track reconstruction up to \(|\eta| = 2.0\).
The TRT also provides electron identification information
based on the fraction of hits (typically 30 in total) above a higher energy-deposit threshold corresponding to transition radiation.

The calorimeter system covers the pseudorapidity range \(|\eta| < 4.9\).
Within the region \(|\eta|< 3.2\), electromagnetic calorimetry is provided by barrel and
endcap high-granularity lead/liquid-argon (LAr) calorimeters,
with an additional thin LAr presampler covering \(|\eta| < 1.8\)
to correct for energy loss in material upstream of the calorimeters.
Hadronic calorimetry is provided by the steel/scintillator-tile calorimeter,
segmented into three barrel structures within \(|\eta| < 1.7\), and two copper/LAr hadronic endcap calorimeters.
The solid angle coverage is completed with forward copper/LAr and tungsten/LAr calorimeter modules
optimized for electromagnetic and hadronic energy measurements, respectively.

The muon spectrometer (MS) provides tracking and trigger capability for muons in the region \(|\eta| < 2.7\). It comprises separate trigger and
high-precision tracking chambers measuring the deflection of muons in a magnetic field generated by the superconducting air-core toroidal magnets.
The field integral of the toroids ranges between \num{2.0} and \qty{6.0}{\tesla\metre}
across most of the detector.
Three layers of precision chambers, each consisting of layers of monitored drift tubes, cover the region \(|\eta| < 2.7\).
These were complemented in the innermost layer of the endcap region by cathode-strip chambers in Run~2,
which were replaced in Run~3 by layers of small-strip thin-gap chambers and Micromegas chambers, both providing precision tracking in the region \(1.3 < |\eta| < 2.7\).
The muon trigger system covers the range \(|\eta| < 2.4\) with resistive-plate chambers in the barrel region, thin-gap chambers in the endcap regions,
and, in Run~3, the aforementioned small-strip thin-gap chambers and Micromegas chambers in the innermost layer of the endcap. The luminosity is measured mainly by the LUCID--2 detector that records Cherenkov light produced in the quartz windows of photomultipliers located close to the beampipe.

Events were selected by the first-level trigger system implemented in custom hardware,
followed by selections made by algorithms implemented in software in the high-level trigger~\cite{TRIG-2016-01,TRIG-2022-01}.
The first-level trigger accepted events from the \qty{40}{\MHz} bunch crossings at a rate close to \qty{100}{\kHz},
which the high-level trigger further reduced in order to record complete events to disk at about \qty{1.25}{\kHz} and \qty{3}{\kHz} in Run~2 and Run~3, respectively.

The Run-3 detector configuration benefits from several upgrades compared with that of Run~2 to maintain high detector performance at the higher pile-up levels of Run~3.
The improvements include a new innermost layer of the MS in the endcap region, which provides higher redundancy and a large reduction in fake muon triggers.
The trigger system also benefits from new digital electronics readout of the LAr calorimeters with significantly increased granularity.
Other updates and further details are provided in Ref.~\cite{GENR-2019-02}. A software suite~\cite{SOFT-2022-02} is used in data simulation, in the reconstruction
and analysis of real and simulated data, in detector operations, and in the trigger and data acquisition
systems of the experiment.


%
\section{Data and simulated event samples}
\label{sec:samples}

The search uses proton--proton collision data recorded by the ATLAS detector during Run~2 and Run~3 of the LHC\@.
The Run-2 data were collected in 2015--2018 at a center-of-mass energy of $\sqrt{s}=13~\TeV$ and correspond to an integrated luminosity of \lumirangetwo.
The Run-3 data were collected in 2022 and 2023 at $\sqrt{s}=13.6~\TeV$ and correspond to an integrated luminosity of \lumirangethree. The primary luminosity measurements are obtained with the LUCID-2 detector~\cite{LUCID2}.
Only data recorded during periods in which the LHC beams were stable and all detector components relevant to this analysis were operational are used~\cite{DAPR-2018-01}.

Samples of simulated events are used to optimize the event selection, determine the signal acceptance and efficiency, and model background processes with prompt leptons\footnote{Prompt leptons are defined as electrons or muons originating
from the hard-scattering process or from the decays of
promptly produced particles, including $\tau$-leptons,
rather than from hadron decays.} or genuine hadronically decaying $\tau$-leptons.
Separate samples are produced for the data-taking conditions and center-of-mass energies of Run~2 and Run~3.
Unless stated otherwise, the simulated event yields are normalized to the corresponding integrated luminosity using the best available theoretical predictions for the production cross sections.
The generators used for the principal signal and background processes are summarized in Table~\ref{tab:generators} and described below.
Backgrounds containing jets misidentified as hadronically decaying $\tau$-leptons, or non-prompt electrons or muons, are estimated primarily with data-driven methods, as discussed in Section~\ref{sec:backgrounds}.

Additional proton--proton interactions in the same or neighboring bunch crossings, referred to as pile-up, are modeled by
overlaying~\cite{SIMU-2020-01} the simulated hard-scattering event
with inelastic proton--proton events generated from a mix of
\EPOS[2.0.1.4]~\cite{Werner:2005jf} and \PYTHIA[8.308]~\cite{Bierlich:2022pfr}.
The \EPOS events were generated with the \EPOS LHC tune~\cite{Pierog:2013ria}
and the \PYTHIA events with the A3 tune~\cite{ATL-PHYS-PUB-2016-017}
and the \NNPDF[2.3lo]~\cite{Ball:2012cx} set of parton distribution functions (PDF).
The simulated events are weighted so that the distribution of the mean number of interactions per bunch crossing matches that observed in data.
The response of the ATLAS detector is modeled either with the full detector simulation based on \textsc{Geant4}~\cite{Agostinelli:2002hh} or, for selected samples, with a fast simulation in which the calorimeter response is parameterized~\cite{SOFT-2010-01,SIMU-2018-04}.
The simulated events are reconstructed with the same software as the collision data. They are corrected to account for residual differences between data and simulation in the trigger, reconstruction, identification, and isolation efficiencies, and in the energy or momentum scales and resolutions of the reconstructed objects.

\subsection{Signal samples}
\label{sec:signal_mc_samples}

The signal consists of a heavy neutral Higgs boson, $H$ or $A$, produced either through ggF or $bbA/H$ and decaying into a pair of $\tau$-leptons.
Signal samples are generated for Higgs-boson masses between 200~\GeV{} and 3~\TeV{}.
The ggF samples are generated at next-to-leading order (NLO) in quantum chromodynamics (QCD) with \POWHEGBOX[v2]~\cite{Nason:2004rx,Frixione:2007nw,Frixione:2007vw,Alioli:2010xd}.
The $bbA/H$ samples are generated at NLO in QCD with \MGNLO[3.3.1]~\cite{Alwall:2014hca} in the four-flavor scheme, in which $b$-quarks are not included as initial-state partons and are produced explicitly in the hard-scattering matrix element. For the MSSM interpretation, the $bbA/H$ production cross sections are obtained from calculations that consistently match the four- and five-flavor schemes, following the LHC Higgs Cross Section Working Group recommendations~\cite{Bahl:2018zmf}.
For all benchmark scenarios, the Higgs-boson masses, mixing, and effective Yukawa couplings are calculated using FeynHiggs~\cite{Heinemeyer:1998yj, Heinemeyer:1998np, Degrassi:2002fi, Frank:2006yh, Hahn:2013ria, Bahl:2016brp, Bahl:2017aev,Bahl:2018qog}. For the determination of the decay widths and branching fractions, HDECAY~\cite{Djouadi:1997yw, Djouadi:2018xqq} and PROPHECY4f~\cite{Bredenstein:2006rh, Bredenstein:2006ha} are additionally used.
For the ggF process inclusive cross sections are obtained with SusHi \cite{Harlander:2012pb, Harlander:2016hcx}, which includes NLO QCD corrections \cite{Spira:1995rr,Harlander:2005rq}, next-to-next-to-leading-order (NNLO) QCD corrections for the top-quark contribution in the effective theory of a heavy top quark \cite{Harlander:2002wh, Anastasiou:2002yz,Ravindran:2003um, Harlander:2002vv, Anastasiou:2002wq} and electroweak effects by light quarks \cite{Aglietti:2004nj, Bonciani:2010ms}. SusHi includes NLO supersymmetric-QCD corrections \cite{Degrassi:2010eu,Degrassi:2011vq,Degrassi:2012vt}  in expansions of heavy SUSY masses.
For both production modes, parton showering, hadronization, and the underlying event are modeled with \PYTHIA[8.230]~\cite{Sjostrand:2014zea}, using the A14 set of tuned parameters~\cite{ATL-PHYS-PUB-2014-021}. The  \NNPDF[3.0nlo] PDF sets are used for the ggF and  $bbA/H$ production modes~\cite{Ball:2014uwa}, respectively. In the context of the \mhsc{} MSSM benchmark scenario, for $m_{A}=500~\GeV$ and $\tanbeta=5$, the expected  production cross sections $\sigma(pp\to H)\times \mathcal{B}(H\to\tau\tau) + \sigma(pp\to A)\times \mathcal{B}(A\to\tau\tau)$ at $\sqrt{s}=13$~\TeV ($13.6$~\TeV) are 13~fb (14~fb) for ggF and 3.2~fb (3.5~fb) for $bbA/H$ production. For $m_{A}=2~\TeV$ and $\tanbeta=30$, the corresponding values are  0.0025~fb (0.0031~fb) and 0.26~fb (0.32~fb), respectively.

The signal samples are generated assuming SM-like Yukawa
interaction vertices, with intrinsic Higgs-boson widths
corresponding to 0.5--3.0\% of their masses.
These widths are small compared with the experimental
resolution.
The interference between the $bbA/H\to bb\tau\tau$ signal
and the $bbZ/\gamma^{\ast}\to bb\tau\tau$ background
is neglected.

\subsection{Background samples}
\label{sec:bkg_mc_samples}

The main simulated background samples describe $\DY$+jets, $W$+jets, $t\bar t$, single-top-quark, and diboson production.
For Run~2, the production of a vector boson in association with jets is modeled with \SHERPA[2.2.11]~\cite{Bothmann:2019yzt}, except for $\DYtautau$, which is modeled with \SHERPA[2.2.14].
For Run~3, all $V$+jets processes are modeled with \SHERPA[2.2.14].
The matrix elements are calculated at NLO in QCD for up to two additional partons and at leading order (LO) for up to five additional partons. %
The matrix-element calculations are matched and merged with the \SHERPA parton shower~\cite{Schumann:2007mg} using the MEPS@NLO prescription~\cite{Hoeche:2011fd,Hoeche:2012yf,Catani:2001cc,Hoeche:2009rj}.
The \NNPDF[3.0nnlo] PDF set~\cite{Ball:2014uwa} and the dedicated set of parton-shower parameters developed by the \SHERPA authors are used.
Additional $\DYtautau$ samples with a dilepton invariant mass above 105~\GeV{} are included to improve the statistical precision in the high-mass region; the overlap with the inclusive samples is removed.
The $V$+jets samples are normalized to cross-section predictions at next-to-next-to-leading order in QCD~\cite{Anastasiou:2003ds}.

For both Run~2 and Run~3, $t\bar t$ production is modeled at NLO with \POWHEGBOX[v2] using the \NNPDF[3.0nlo] PDF set.
The \hdamp parameter, which regulates the transverse momentum of the first additional emission, is set to $1.5\,m_t$~\cite{ATL-PHYS-PUB-2016-020}.
The $t\bar t$ process samples are normalized to cross-section predictions calculated at NNLO in QCD with resummation at  Next-to-Next-to-Leading Logarithmic (NNLL) accuracy.
Single-top-quark production in the $t$-channel, $s$-channel, and in association with a $W$ boson is also generated at NLO with \POWHEGBOX[v2]~\cite{Frederix:2012dh}.
The $t$-channel process is generated in the four-flavor scheme, while the $s$-channel and $tW$ processes are generated in the five-flavor scheme. The single-top-quark samples are normalized to cross-section predictions calculated at NLO in QCD\@.
The diagram-removal prescription is used to treat the interference between $tW$ and $t\bar t$ production~\cite{Frixione:2008yi}.
For all top-quark samples, parton showering, hadronization, and the underlying event are modeled with \PYTHIA[8] using the A14 tune and the \NNPDF[2.3lo] PDF set.
The decays of bottom- and charm-hadrons are modeled with \EVTGEN[1.6.0]~\cite{Lange:2001uf}.

Diboson production, comprising $WW$, $WZ$, and $ZZ$ processes, is simulated with \SHERPA[2.2.12] and \SHERPA[2.2.14] for Run~2 and with \SHERPA[2.2.14] for Run~3~\cite{Bothmann:2019yzt}.
The samples include off-shell contributions and Higgs-boson diagrams where relevant.
For fully leptonic and semileptonic final states, matrix elements are calculated at NLO in QCD for up to one additional parton and at LO for up to three additional partons.
They are matched and merged with the \SHERPA parton shower using the MEPS@NLO prescription.
Virtual QCD corrections are provided by \OPENLOOPS~\cite{Buccioni:2019sur,Cascioli:2011va,Denner:2016kdg}, and the \NNPDF[3.0nnlo] PDF set is used.

\begin{table}[tbp]
\centering
\caption{Matrix-element generators and parton-shower programs used for the signal and background processes. The quoted perturbative order refers to the matrix-element calculation. The symbol $V$ denotes a $W$ or $Z$ boson.}
\label{tab:generators}
\footnotesize
\begin{tabular}{lllll}
\toprule
Process & Data-taking period & Matrix-element generator & Parton shower and &  Matrix-element \\
&                    &                          & hadronization     &  PDF   \\
\midrule
$gg\to A/H$ & Run~2 and Run~3 & \POWHEGBOX[v2] (NLO) & \PYTHIA[8.230] & \NNPDF[3.0nlo] \\
$b\bar bA/H$ & Run~2 and Run~3 & \MGNLO[3.3.1] (NLO) & \PYTHIA[8.230] & \NNPDF[3.0nlo] \\
$V$+jets & Run~2 & \SHERPA[2.2.11] (NLO+LO),  & \SHERPA[2.2.11], & \NNPDF[3.0nnlo]  \\
&       & $\DYtautau$: \SHERPA[2.2.14] (NLO+LO) & $\DYtautau$: \SHERPA[2.2.14] &  \NNPDF[3.0nnlo] \\
& Run~3 & \SHERPA[2.2.14] (NLO+LO) & \SHERPA[2.2.14] & \NNPDF[3.0nnlo] \\
$t\bar t$ and single top & Run~2 and Run~3 & \POWHEGBOX[v2] (NLO) & \PYTHIA[8.230] & \NNPDF[3.0nlo] \\
Diboson & Run~2 & \SHERPA[2.2.12] (NLO+LO), & \SHERPA[2.2.12], &  \NNPDF[3.0nnlo] \\
&       & \SHERPA[2.2.14] (NLO+LO) &  \SHERPA[2.2.14] & \NNPDF[3.0nnlo] \\
& Run~3 & \SHERPA[2.2.14] (NLO+LO) & \SHERPA[2.2.14] & \NNPDF[3.0nnlo] \\
\bottomrule
\end{tabular}
\end{table}


%
\section{Event reconstruction}
\label{sec:objectreco}

The primary vertex of an event is selected as the reconstructed proton--proton collision vertex with the largest scalar sum of the squared transverse momenta of its associated tracks~\cite{IDTR-2021-01}. Electron candidates are reconstructed from clusters of energy deposits in the electromagnetic calorimeter that are matched to tracks in the inner detector~\cite{PERF-2017-01,EGAM-2021-02}.
Electron candidates used in the initial object selection are required to have $\pt>15~\GeV$, $|\eta|<2.47$, excluding the transition region between the barrel and
endcap LAr calorimeters ($1.37 < |\eta| < 1.52$), and to satisfy the \texttt{loose} likelihood-based identification criterion.
After the removal of overlaps with other reconstructed objects, which is described below in this section, electrons used in the event selection must satisfy the \texttt{medium} identification criterion, with an efficiency of about 80\%~\cite{EGAM-2021-01}, and the \texttt{Tight\_VarRad} isolation requirement~\cite{EGAM-2021-01}, which uses tracking and calorimeter information in cones with size depending on the electron transverse momentum.

Muon candidates are reconstructed by combining tracks measured independently in the inner detector and the muon spectrometer~\cite{PERF-2015-10,MUON-2018-03}.
Muon candidates entering the initial object selection must have $\pt>10~\GeV$, $|\eta|<2.47$, and satisfy the  \texttt{loose} identification criterion~\cite{MUON-2018-03}.
Those retained after overlap removal and used in the event selection are required to satisfy the  \texttt{medium} identification criterion, which has an identification efficiency close to 96\%~\cite{MUON-2018-03}, and the \texttt{Tight\_VarRad} isolation requirement~\cite{MUON-2018-03}.

Jets are reconstructed from particle-flow objects using the anti-$k_t$ algorithm with radius parameter $R=0.4$~\cite{PERF-2015-09, Cacciari:2008gp,Fastjet}.
Their energies are corrected for contributions from pile-up and calibrated using simulation-based and in situ corrections~\cite{JETM-2018-05}.
Quality requirements suppress jets arising from calorimeter noise and non-collision backgrounds~\cite{ATLAS-CONF-2015-029}, while vertex-tagging criteria based on tracking and calorimeter information reduce the contribution from jets produced in pile-up interactions~\cite{PERF-2014-03}.
Jets used in the analysis are required to have $\pt>20~\GeV$ and $|\eta|<2.5$.
Jets containing $b$-hadrons are identified with the GN2 multivariate algorithm~\cite{FTAG-2023-05}, using a working point corresponding to an average efficiency of 85\% for $b$-jets in simulated $t\bar t$ events~\cite{FTAG-2018-01,FTAG-2023-10}.

Leptonic $\tau$-lepton decays are reconstructed from the charged light-lepton ($e$ or $\mu$) in the decay.
Hadronic $\tau$-lepton decays typically contain one or three charged pions, up to two neutral pions, and a neutrino.
The visible decay products, denoted by \tauhadvis, are reconstructed from jets built from calorimeter topological clusters with the anti-$k_t$ algorithm and radius parameter $R=0.4$~\cite{ATL-PHYS-PUB-2022-044}.
The seeding jets are required to have $\pt>10~\GeV$ and $|\eta|<2.5$.
A recurrent neural network (RNN) discriminant, based on the properties of tracks and calorimeter clusters associated with the candidate as well as higher-level observables, is used to distinguish genuine hadronic $\tau$-lepton decays from jets initiated by quarks or gluons~\cite{ATL-PHYS-PUB-2022-044}.
Identification working points are defined with increasing jet rejection and decreasing signal efficiency.
An additional multivariate discriminant suppresses electrons misidentified as \tauhadvis candidates.
The \tauhadvis candidates considered in the analysis must have one or three associated tracks, total electric charge $\pm1$, $\pt>20~\GeV$, and $|\eta|<2.5$, excluding the transition region between the barrel and endcap electromagnetic calorimeters, $1.37<|\eta|<1.52$.
A minimal requirement on the RNN output is imposed at the object-reconstruction stage; the tighter identification requirements used to define the signal and control regions vary, and are specified in Section~\ref{sec:selection}.

A single track or calorimeter energy deposit can contribute to more than one reconstructed object, because they are not formed from mutually exclusive detector signals.
Such ambiguities are resolved according to the sequential overlap-removal procedure described in Ref.~\cite{HIGG-2019-09}, which is based on shared tracks and the angular separation between objects.
In particular, \tauhadvis candidates close to electrons or muons are removed, jets overlapping with selected light-leptons or \tauhadvis candidates are discarded, and remaining electrons or muons close to jets are rejected.
A dedicated treatment is applied to muons overlapping with jets containing only a small number of tracks, to retain genuine high-momentum muons while rejecting jets reconstructed from energy deposits associated with the muon.

The missing transverse momentum vector, \metvec, is calculated as the negative vector sum of the transverse momenta of the calibrated electrons, muons, \tauhadvis candidates, and jets retained after overlap removal~\cite{JETM-2020-03}.
A track-based soft term formed from tracks associated with the primary vertex but not with any of these objects is also included.
The magnitude of \metvec{} is denoted by \met.
%


%
\section{Event selection}
\label{sec:selection}

The search is performed in the \lephad{} and \hadhad{} final states.
Within the \lephad{} channel, the final states in which the leptonic $\tau$-lepton decays into an electron ($\ehad{}$) and a muon ($\muhad{}$) are treated separately.
The selections are designed for heavy resonances
for which the visible decay products of the two $\tau$-leptons tend to be nearly back-to-back in the transverse plane.
The principal requirements defining the signal regions (SR) are discussed in the following sections and summarized in Table~\ref{tab:event_selection}.

\subsection{The \lephad{} channel}
\label{sec:lephad_selection}

Events in the \lephad{} channel are selected using a combination of single-electron and single-muon triggers~\cite{TRIG-2018-05,TRIG-2018-01}.
During Run~2, the lowest transverse-momentum thresholds of the electron and muon triggers were in the range of 24--26~\GeV{} and of 20--26~\GeV{}, respectively, depending on the data-taking period.
The corresponding thresholds in Run~3 were 26~\GeV{} for electrons and 24~\GeV{} for muons.
These triggers imposed isolation requirements and were complemented by higher-threshold triggers with no isolation requirements, extending the efficiency for high-\pt{} light-leptons.
The selected electron or muon is required to be geometrically matched within $\Delta R=0.1$ to the corresponding trigger object.

Events must contain exactly one isolated electron or muon and exactly one \tauhadvis{} candidate, while events containing an additional electron or muon satisfying the \texttt{loose} identification criterion are rejected.
To suppress background processes, the electrons and muons are required to have \pt$>40~\GeV$.
The \tauhadvis{} candidate is required to have \pt$>25~\GeV$ and to satisfy the \texttt{medium} identification criterion, with a target efficiency of 75\% (60\%) for 1-track (3-track) \tauhadvis{} candidates.
In the $\ehad$ final state, it must additionally satisfy the \texttt{medium} electron-rejection criterion, which suppresses the background from $Z\to ee$ events in which an electron is reconstructed as a hadronic $\tau$-lepton decay.

The light-lepton ($e$ or $\mu$, denoted by $\ell$) and the \tauhadvis{} candidate are required to have opposite electric charge and an azimuthal separation $ \left|\Delta\phi\left(\ell,\tauhadvis\right)\right|>2.4$. %
The transverse mass formed from the light-lepton and the missing transverse momentum,
\begin{equation}
m_{\mathrm T}\left(\ell,\met\right)
\equiv
\sqrt{2\pt^{\ell}\met
\left[1-\cos\Delta\phi\left(\ell,\met\right)\right]},
\label{eq:mt_lep_met}
\end{equation}
is required to be less than 40~\GeV.
This requirement strongly suppresses $W$+jets events, for which the charged light-lepton and the missing transverse momentum commonly originate from the same $W$-boson decay.
No further requirement is imposed on \met.

\subsection{The \hadhad{} channel}
\label{sec:hadhad_selection}

Events in the \hadhad{} channel are selected using single-$\tau$-lepton triggers~\cite{ATLAS-CONF-2017-061,TRIG-2019-03,TRIG-2024-01-LOCAL}.
The trigger \pt{} thresholds were 80~\GeV, 125~\GeV, or 160~\GeV{} during Run~2, depending on the data-taking period, and 160~\GeV{} during Run~3.
The leading-\pt{} \tauhadvis{} candidate must be geometrically matched to the trigger object within $\Delta R=0.1$ and must have a transverse momentum at least 5~\GeV{} above the applicable trigger threshold.
The corresponding offline requirements are therefore $\tauhadvis^{1}$ \pt$>85~\GeV$, $>130~\GeV$, or $>165~\GeV$.

Events are required to contain exactly two \tauhadvis{} candidates and no selected electrons or muons.
The leading \tauhadvis{} candidate must satisfy the \texttt{medium} identification criterion, while the subleading candidate must  have \pt$>65~\GeV$ and satisfy the \texttt{loose} criterion with target efficiency of 85\% (75\%) for 1-track (3-tracks) \tauhadvis{} candidates.
The two candidates are required to have opposite electric charge and to satisfy $ \left|\Delta\phi\left(\tauhadvis^{1},\tauhadvis^{2}\right)\right|>2.7$. %
The azimuthal-separation requirement retains the characteristic topology of a heavy resonance decay while suppressing multijet and $\DYtautau$ events that tend to have a more strongly boosted $\tau\tau$ system.

\subsection{Event categorization and discriminating variable}
\label{sec:event_categories}

Events satisfying either the \lephad{} or \hadhad{} selection are divided into two mutually exclusive categories according to the presence of jets identified as containing $b$-hadrons.
Events with at least one $b$-tagged jet enter the $b$-tag category, which provides enhanced sensitivity to $bbA/H$ production.
Events with no $b$-tagged jets enter the $b$-veto category, which is most sensitive to ggF production.
The principal discriminating variable used in both the \lephad{} and \hadhad{} channels is the total transverse mass,
\begin{equation}
\mttot \equiv
\sqrt{ m_{\mathrm T}^{2}(a, \met{})+ m_{\mathrm T}^{2}(b, \met{})+ m_{\mathrm T}^{2}(a, b) },
\label{eq:mttot}
\end{equation}
where $a$ and $b$ denote the visible decay products of the two $\tau$-leptons: an electron or muon and a \tauhadvis candidate in the \lephad{} channel, or the two \tauhadvis candidates in the \hadhad{} channel.
The \mttot{} variable provides good separation between the signal and the reducible backgrounds described in Section~\ref{sec:backgrounds}, and it is used as the final discriminating variable in each SR.

\begin{table}[htb]
\caption{Summary of the principal event-selection requirements in the \lephad{} and \hadhad{} channels. The leading and subleading \tauhadvis{} candidates in the \hadhad{} channel are denoted by $\tauhadvis^{1}$ and $\tauhadvis^{2}$, respectively. The transverse-momentum requirement on $\tauhadvis^{1}$ depends on the single-$\tau$-lepton trigger used in the corresponding data-taking period.}
\label{tab:event_selection}
\centering
\small
\renewcommand{\arraystretch}{1.3}
\begin{tabular}{p{0.20\linewidth}p{0.33\linewidth}p{0.39\linewidth}}
\toprule
Requirement & \lephad{} & \hadhad{} \\
\midrule
Trigger & single electron or muon & single $\tau$-lepton \\
Light-leptons & exactly one isolated $e$ or $\mu$ & veto selected $e$ and $\mu$ \\
Light-lepton \pt{} & $>40~\GeV$         & -- \\
\tauhadvis{}       & exactly one & exactly two \\
\tauhadvis{} \pt{} & $>25~\GeV$ & $\tauhadvis^{1}$: $>85$, 130, or 165~\GeV; \\
&            &  $\tauhadvis^{2}$: $>65~\GeV$ \\
\tauhadvis{} identification & \texttt{medium} & \texttt{medium} ( $\tauhadvis^{1}$), \texttt{loose} ( $\tauhadvis^{2}$) \\
Charge product & $q(\ell)q(\tauhadvis)<0$ & $q(\tauhadvis^{1})q(\tauhadvis^{2})<0$ \\
Azimuthal separation & $|\Delta\phi(\ell,\tauhadvis)|>2.4$ & $|\Delta\phi(\tauhadvis^{1},\tauhadvis^{2})|>2.7$ \\
Transverse mass & $m_{\mathrm T}(\ell,\met)<40~\GeV$ & -- \\
\bottomrule
\end{tabular}
\end{table}


%

%
\section{Background estimation}
\label{sec:backgrounds}

The background contributions are classified according to the origin of the reconstructed electron or muon and of the \tauhadvis{} candidates.
Processes in which the selected objects originate from prompt light-leptons and genuine hadronic $\tau$-lepton decays are modeled with simulation.
The same approach is used for the smaller contributions in which an electron or muon is reconstructed as a \tauhadvis{} candidate; data-derived corrections are applied to the corresponding misidentification probabilities.
Small contributions containing a genuine \tauhadvis{} candidate and a non-prompt or misidentified electron or muon are also taken from simulation.

Backgrounds containing quark- or gluon-initiated jets reconstructed as \tauhadvis{} candidates, or non-prompt or misidentified electrons or muons, are reducible backgrounds. They are determined using data-driven (fake-factor method) or semi-data-driven techniques.
The principal background components and their estimation methods are summarized in Table~\ref{tab:background_overview}.
Throughout this section, contributions other than the process targeted by a given data-driven method are estimated using simulation.%

\begin{table}[!htb]
\centering
\caption{Summary of the principal background components and their estimation methods. A ``jet'' denotes a quark- or gluon-initiated jet reconstructed as a light-lepton or a \tauhadvis{} candidate.}
\label{tab:background_overview}
\small
\begin{tabular}{@{}p{0.13\linewidth}p{0.28\linewidth}p{0.27\linewidth}p{0.24\linewidth}@{}}
\toprule
Channel & Origin of selected objects & Principal processes & Estimation method \\
\midrule
\lephad{} & Prompt $\ell$ and genuine \tauhadvis{} & $\DYtautau$, top-quark and diboson production & Simulation \\
\lephad{} & Prompt $\ell$ and jet$\to\tauhadvis$ & $W$+jets in the $b$-veto category; top-quark production in the $b$-tag category & Data-driven \tauhadvis{} fake factor \\
\lephad{} & Non-prompt or misidentified $\ell$ and jet$\to\tauhadvis$ & Multijet production & Data-driven lepton fake factor \\
\hline
\hadhad{} & Two genuine \tauhadvis{} candidates & $\DYtautau$ and top-quark production & Simulation \\
\hadhad{} & One or two jet$\to\tauhadvis$ candidates in non-multijet events & $W$+jets and top-quark production & Simulation corrected with data-derived misidentification probabilities \\
\hadhad{} & Two jet$\to\tauhadvis$ candidates & Multijet production & Data-driven \tauhadvis{} fake factor \\
\bottomrule
\end{tabular}
\end{table}

\subsection{Estimation of reducible backgrounds in the \lephad{} channel}
\label{sec:background_lephad}

The dominant reducible background in the \lephad{} channel contains a prompt electron or muon and a jet misidentified as a \tauhadvis{} candidate.
It arises mainly from $W$+jets production in the $b$-veto category and from $t\bar t$ and single-top-quark production in the $b$-tag category. These processes account for about 40\% (25\%) of the total background in the  $b$-veto ($b$-tag) category for Run 2, and 45\% (30\%) in the  $b$-veto ($b$-tag) category for Run 3.
A second reducible component consists predominantly of multijet events in which the selected light-lepton is non-prompt or is a misidentified jet and the \tauhadvis{} candidate also originates from a jet.
The two background components have different jet-flavor compositions and therefore different \tauhadvis{} misidentification probabilities~\cite{TAUP-2023-01}; they are estimated separately.
Simulated events in which the selected \tauhadvis{} candidate originates from a jet are excluded from the simulated-background templates to avoid double counting with the data-driven estimates.  The misidentification probabilities are derived separately for Run-2 and Run-3 data.

\subsubsection{Multijet background}
\label{sec:background_lephad_multijet}

The multijet contribution is estimated with a lepton fake-factor method.
A lepton fake-factor region (L-FR) is defined using the signal-region kinematic requirements, except that the \tauhadvis{} candidate is required to fail the \texttt{very-loose} identification criterion.
This requirement suppresses events containing genuine hadronic $\tau$-lepton decays and provides a sample enriched in multijet production.
The lepton fake-factor is the ratio of the numbers of events in which the light-lepton passes and fails the nominal isolation requirement ($N_{\mathrm{data}}^{\mathrm{iso}}$, $N_{\mathrm{data}}^{\mathrm{anti\text{-}iso}}$), after subtracting the non-multijet contributions from simulation ($N_{\mathrm{non\text{-}MJ}}^{\mathrm{iso}}$, $N_{\mathrm{non\text{-}MJ}}^{\mathrm{anti\text{-}iso}}$):
\begin{equation}
f_{\ell}^{\mathrm{MJ}}(\pt^{\ell})
=
\frac{
N_{\mathrm{data}}^{\mathrm{iso}}
-N_{\mathrm{non\text{-}MJ}}^{\mathrm{iso}}
}{
N_{\mathrm{data}}^{\mathrm{anti\text{-}iso}}
-N_{\mathrm{non\text{-}MJ}}^{\mathrm{anti\text{-}iso}}
}
\bigg|_{\mathrm{L\text{-}FR}}.
\label{eq:lepton_fake_factor}
\end{equation}
The non-multijet contributions in the L-FR arise mainly from $W$+jets and top-quark events with a prompt electron or muon and a jet misidentified as a \tauhadvis{} candidate.
The fake factor is parameterized as a function of the light-lepton \pt{} and is measured separately for electrons and muons and for the $b$-tag and $b$-veto categories.
The separation by leptonic flavor accounts for the different probability for a jet to be reconstructed as an electron than as a muon, while the separation by category accounts for the larger contribution from non-prompt leptons in events with $b$-jets.
The parameterization also accommodates changes in the trigger and isolation requirements across the data-taking periods.

The fake factor ($ f_{\ell}^{\mathrm{MJ}}$) is applied to events satisfying the signal-region selection except that the light-lepton fails the isolation requirement (SR-like).
After subtraction of the non-multijet contribution, the multijet yield in the SR is obtained as
\begin{equation}
N_{\mathrm{MJ}}^{\mathrm{SR}}
=
f_{\ell}^{\mathrm{MJ}}
\left(
N_{\mathrm{data}}^{\mathrm{anti\text{-}iso}}
-N_{\mathrm{non\text{-}MJ}}^{\mathrm{anti\text{-}iso}}
\right)_{\mathrm{SR\text{-}like}},
\label{eq:lephad_multijet_estimate}
\end{equation}
where the fake factor is applied event by event according to the lepton \pt{} and event category.
The same fake factor is applied to events in the $W/t$-FR and in the signal-region-like sample described in Section~\ref{sec:background_lephad_jettotau} in which the light-lepton fails the isolation requirement, to estimate the corresponding multijet contributions $N_{\mathrm{MJ}}$.

\subsubsection{Background with a jet misidentified as a \tauhadvis{} candidate}
\label{sec:background_lephad_jettotau}

The background containing a prompt lepton and a jet misidentified as a \tauhadvis{} candidate is estimated using a second fake factor, denoted by $f_{j\to\tau}^{W/t}$.
The fake factor is measured in a control region enriched in $W$+jets and top-quark events ($W/t$-FR).
This region is obtained by applying the signal-region selection except that the requirement $m_{\mathrm T}(\ell,\met)<40~\GeV$ is replaced by
$ 60<m_{\mathrm T}(\ell,\met)<110~\GeV$ in the $b$-tag category, and by $60<m_{\mathrm T}(\ell,\met)<170~\GeV$ in the $b$-veto category. The lower boundary suppresses multijet events and makes the region statistically independent of the SR.
The different upper boundaries are chosen to retain sufficient data while limiting residual dependence of the fake factor on the background composition. %

The numerator of $f_{j\to\tau}^{W/t}$ contains events in which the \tauhadvis{} candidate satisfies the \texttt{medium} identification criterion.
The denominator contains events in which it satisfies the \texttt{very-loose} criterion but fails the \texttt{medium} criterion (anti-ID).
The multijet contribution  estimated with Eq.~\eqref{eq:lephad_multijet_estimate} and backgrounds containing a genuine \tauhadvis{} candidate or a lepton reconstructed as a \tauhadvis{} candidate are subtracted.  After the subtraction of the backgrounds other than the targeted jet-induced component, the fake factor is
\begin{equation}
f_{j\to\tau}^{W/t}(n_{\mathrm{trk}}, \tauhadvis{}~\pt{},  w_{\tau})
=
\frac{
N_{\mathrm{data}}^{\mathrm{medium}}
-N_{\mathrm{MJ}}^{\mathrm{medium}}
-N_{\mathrm{other}}^{\mathrm{medium}}
}{
N_{\mathrm{data}}^{\mathrm{anti-ID}}
-N_{\mathrm{MJ}}^{\mathrm{anti-ID}}
-N_{\mathrm{other}}^{\mathrm{anti-ID}}
}
\bigg|_{W/t\text{-}\mathrm{FR}},
\label{eq:wtop_fake_factor}
\end{equation}
where $n_{\mathrm{trk}}$ is the number of associated tracks, and $w_{\tau}$ is the width of the \tauhadvis{} candidate~\cite{STDM-2011-38}.
The dependence on $w_{\tau}$ accounts for differences in the quark- and gluon-jet composition between the control and signal regions that are not fully described by the \tauhadvis{} \pt{} and track multiplicity alone~\cite{TAUP-2023-01}.
The fake factors are measured separately for the \taue\tauhad{} and \taumu\tauhad{} final states and for the two $b$-jet categories.

The fake factor is applied to a signal-region-like sample in which the \tauhadvis{} candidate satisfies the \texttt{very-loose} criterion but fails the \texttt{medium} criterion.
The backgrounds other than the targeted jet-induced component are subtracted before the weighting is applied: $N_{j\to\tau}^{\mathrm{SR}}  =  f_{j\to\tau}^{W/t}  \left(    N_{\mathrm{data}}^{\mathrm{anti\text{-}ID}} - N_{\mathrm{MJ}}^{\mathrm{anti\text{-}ID}}  - N_{\mathrm{other}}^{\mathrm{anti\text{-}ID}} \right)$.
The small contribution from $\DY$+jets events with a jet misidentified as a \tauhadvis{} candidate is included in this estimate.

\subsection{Background estimation in the \hadhad{} channel}
\label{sec:background_hadhad}

The $\DY$+jets (top-quark) production is the dominant background in the \hadhad{} channel for the $b$-veto ($b$-tag) category, while multijet production is sub-dominant in both categories. The  $\DY$+jets production accounts for 60\% (50\%) of the total background in the  $b$-veto category for Run 2 (Run 3), while top-quark production accounts for 55\% (45\%) of the total background  in the  $b$-tag category for Run 2 (Run 3).
Smaller contributions arise from $W$+jets and diboson production, as well as other subdominant processes.
Events containing two genuine \tauhadvis{} candidates, or a candidate originating from an electron or muon, are estimated using simulation.
Events from non-multijet processes containing a jet misidentified as a \tauhadvis{} candidate are also estimated using simulation, but \tauhadvis{} misidentification probabilities measured in data are applied.
The multijet contribution, in which both selected candidates generally originate from jets, is estimated from data.  The misidentification probabilities are derived separately for Run-2 and Run-3 data.

\subsubsection{Jet-induced backgrounds from non-multijet processes}
\label{sec:background_hadhad_nonmultijet}

The probabilities for a jet to satisfy the \tauhadvis{} identification requirement are measured in a sample of $\mu+\text{jets}$ events selected with a single-muon trigger.
Events are required to contain exactly one isolated muon and a \tauhadvis{} candidate with \pt$>65~\GeV$.
The muon and \tauhadvis{} candidate must satisfy $|\Delta\phi(\mu,\tauhadvis)|>2.7$, and $m_{\mathrm T}(\mu,\met)>40~\GeV$ is required to suppress multijet production.
The sample is divided into $b$-tag and $b$-veto categories, providing regions enriched in top-quark and $W$+jets production, respectively.
Contributions containing a genuine \tauhadvis{} candidate are subtracted using simulation.

For a given identification requirement, the jet-to-\tauhadvis{} misidentification probability is defined as the number of data events that pass the identification requirement divided by the total number of events that pass or fail the requirement. Events from processes with genuine $\tau$-lepton decays ($N_{\mathrm{other}}^{\mathrm{pass}}$, $N_{\mathrm{other}}^{\mathrm{fail}}$) are subtracted:
\begin{equation}
r_{j\to\tau}(n_{\mathrm{trk}}, \tauhadvis{}~\pt{})
=
\frac{
N_{\mathrm{data}}^{\mathrm{pass}}-N_{\mathrm{other}}^{\mathrm{pass}}
}{
\left(N_{\mathrm{data}}^{\mathrm{pass}}-N_{\mathrm{other}}^{\mathrm{pass}}\right)
+
\left(N_{\mathrm{data}}^{\mathrm{fail}}-N_{\mathrm{other}}^{\mathrm{fail}}\right)
},
\label{eq:hadhad_fake_rate}
\end{equation}
Separate probabilities are measured for the leading candidate to satisfy the \texttt{medium} identification and single-$\tau$-lepton trigger requirements, and for the subleading candidate to satisfy the \texttt{loose} identification requirement.
They are also determined separately for opposite-sign and same-sign candidate pairs. %

For simulated $W$+jets, top-quark and $\DY$+jets events in which a selected \tauhadvis{} candidate originates from a jet, the corresponding identification or trigger requirement is removed and the event is weighted with the probability in Eq.~\eqref{eq:hadhad_fake_rate}.
For regions requiring a candidate to fail an identification criterion, the complementary probability, $1-r_{j\to\tau}$, is used.
This procedure corrects the jet-to-\tauhadvis{} misidentification rate while retaining events that would otherwise be rejected, thereby improving the statistical precision of the estimate.

\subsubsection{Multijet background}
\label{sec:background_hadhad_multijet}

The multijet background is estimated with a \tauhadvis{} fake-factor method.
The fake-factor region (MJ-FR) is defined using the signal-region requirements, except that the azimuthal separation of the two candidates is required to satisfy $2.1<\left|\Delta\phi(\tauhadvis^{1},\tauhadvis^{2})\right|<2.7$.
This region is kinematically close to the SR while being enriched in multijet events. The fake factor is defined as the number of data events passing the $\tau$-lepton \texttt{loose} identification requirement ($N_{\mathrm{data}}^{\mathrm{loose}}$) divided by the number of events failing the requirement ($N_{\mathrm{data}}^{\mathrm{fail\ loose}}$).
After subtracting all non-multijet contributions ($N_{\mathrm{non\text{-}MJ}}^{\mathrm{loose}}$, $N_{\mathrm{non\text{-}MJ}}^{\mathrm{fail\ loose}}$), including the jet-induced backgrounds corrected with Eq.~\eqref{eq:hadhad_fake_rate}, the fake factor is defined from the subleading \tauhadvis{} candidate as
\begin{equation}
f_{\hadhad}^{\mathrm{MJ}}(\pt^{\tauhadvis^{2}},n_{\mathrm{track}}^{\tauhadvis^{2}})
=
\frac{
N_{\mathrm{data}}^{\mathrm{loose}}-N_{\mathrm{non\text{-}MJ}}^{\mathrm{loose}}
}{
N_{\mathrm{data}}^{\mathrm{fail\ loose}}-N_{\mathrm{non\text{-}MJ}}^{\mathrm{fail\ loose}}
}
\bigg|_{\mathrm{MJ\text{-}FR}}.
\label{eq:hadhad_multijet_fake_factor}
\end{equation}
The fake factor is parameterized as a function of the subleading candidate \pt{}, $\smash{\pt^{\tauhadvis^{2}}}$,  and $\smash{n_{\mathrm{track}}^{\tauhadvis^{2}}}$, its track multiplicity, and is determined separately for the $b$-tag and $b$-veto categories.
The separation by $b$-jet category accounts for differences in the fraction of \tauhadvis{} candidates originating from heavy-flavor jets.

The fake factor is applied to events satisfying the signal-region selection except that the subleading \tauhadvis{} candidate fails the \texttt{loose} identification criterion.
Following subtraction of the non-multijet contribution, the multijet prediction in the SR is $N_{\mathrm{MJ}}^{\mathrm{SR}}  =  f_{\hadhad}^{\mathrm{MJ}}  \left(    N_{\mathrm{data}}^{\mathrm{fail\ loose}} - N_{\mathrm{non\text{-}MJ}}^{\mathrm{fail\ loose}}  \right)_{\mathrm{SR\text{-}like}}$.
The fake factor is applied event by event according to the \pt{} and track multiplicity of the subleading candidate.

\subsection{Validation and uncertainties}
\label{sec:background_validation}

\begin{figure}[tbp]
\centering
\subfloat[]{
\includegraphics[width=0.40\textwidth]{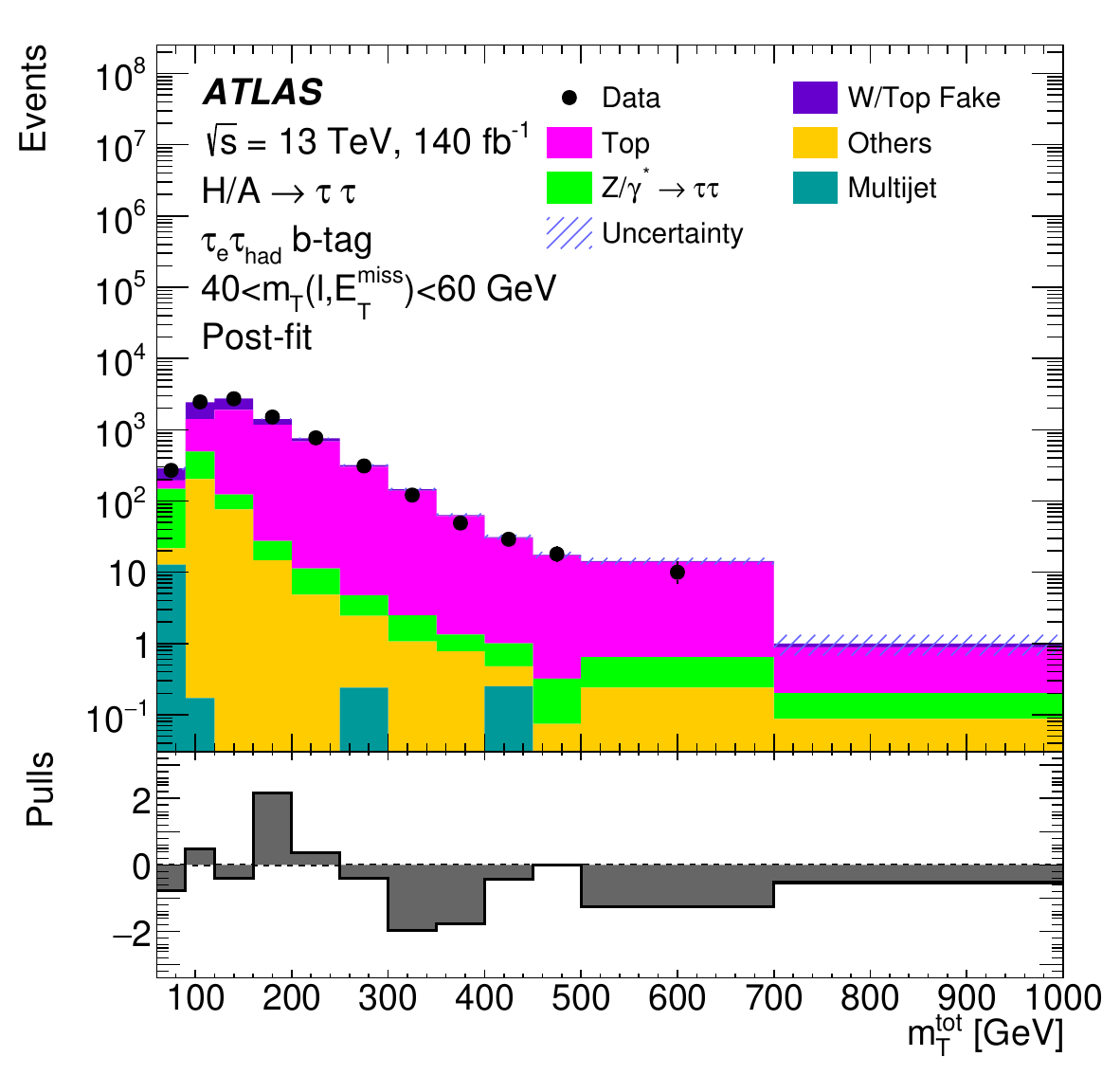} %
\label{fig:ss_btag_hadhad_run2}}
\subfloat[]{
\includegraphics[width=0.40\textwidth]{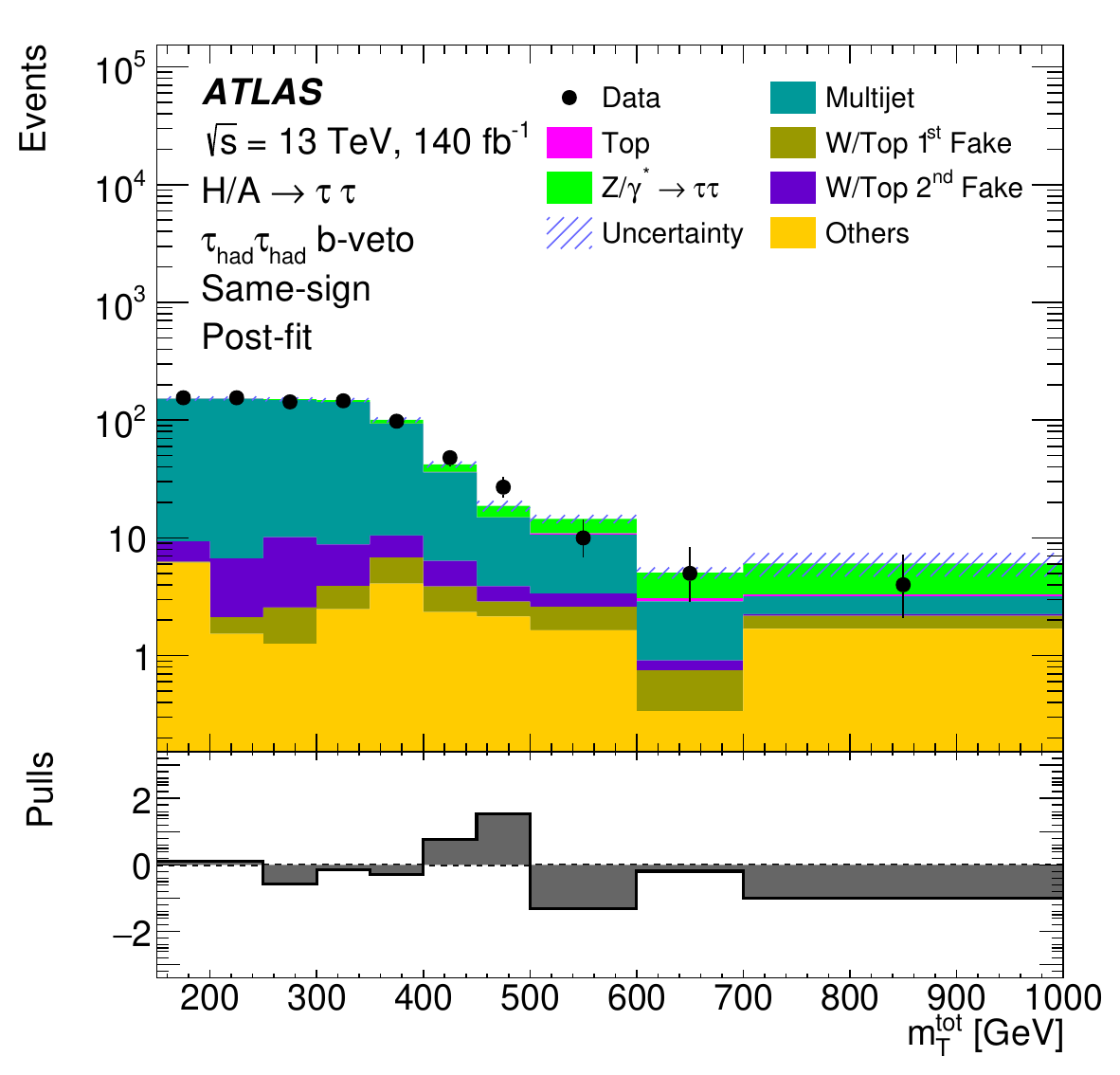}
\label{fig:ss_bveto_hadhad_run2}}
\\
\subfloat[]{
\includegraphics[width=0.40\textwidth]{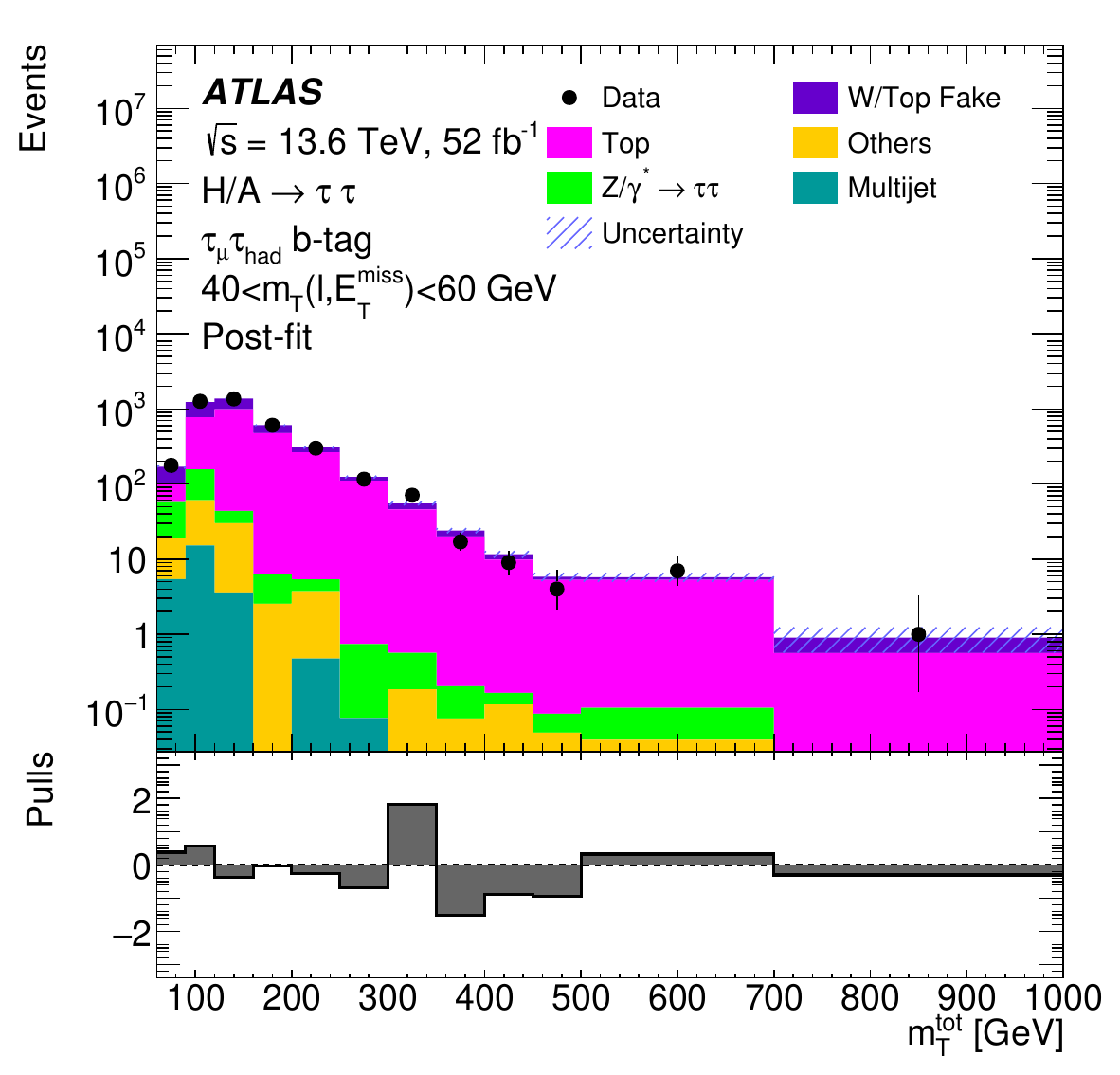} %
\label{fig:ss_btag_hadhad_run3}}
\subfloat[]{
\includegraphics[width=0.40\textwidth]{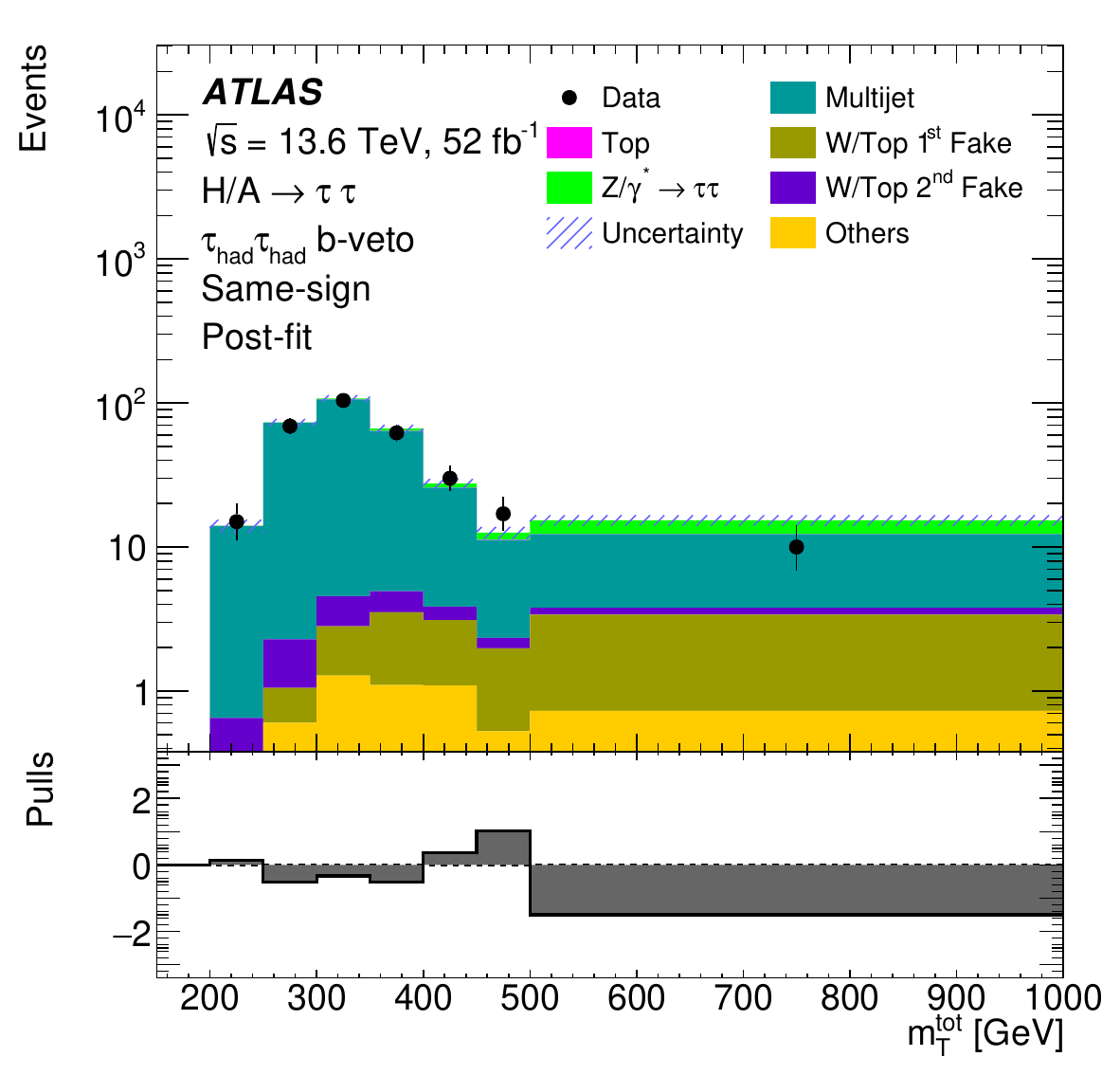}
\label{fig:ss_bveto_hadhad_run3}}
\caption{Distributions of $m_\text{T}^{\text{tot}}$ in the validation regions of the $\tau_{\text{lep}}\tau_{\text{had}}$ and $\tau_{\text{had}}\tau_{\text{had}}$ channels, obtained after the statistical fit described in Section~\ref{sec:statistics}. The distributions are obtained prior to assigning additional shape uncertainties.
The shown distributions are  (a) Run~2 $b$-tag $\tau_{e}\tau_{\text{had}}$, (b) Run~2 $b$-veto $\tau_{\text{had}}\tau_{\text{had}}$, (c) Run~3 $b$-tag $\tau_{\mu}\tau_{\text{had}}$, and (d) Run~3 $b$-veto $\tau_{\text{had}}\tau_{\text{had}}$ categories.
The background predictions
and their uncertainties are obtained from a fit under the
background-only hypothesis. The overflow  is included in the final bin.
The background component labeled ``WTop Fake'' corresponds to events containing a jet
misidentified as a $\tau_{\text{had-vis}}$ candidate, predominantly from $W$+jets and top-quark production.
In the  $\tau_{\text{had}}\tau_{\text{had}}$ channel, ``WTop 1st Fake'' (``WTop 2nd Fake'') denotes the contribution associated
with a jet misidentified as the leading (subleading) $\tau_{\text{had-vis}}$. The ``Top'' component includes $t\bar t$ and
single-top-quark production, excluding the jet-induced contributions included in the fake-background estimates.
The ``Others'' component includes smaller background processes such as diboson and other $W/Z$+jets backgrounds
not shown separately.
The lower panels show the pull in each bin,
defined as $(n_{\textrm{obs}}-n_{\textrm{pred}})/\sigma_{\textrm{tot}}$, where $n_{\textrm{obs}}$ is the number of data events,
$n_{\textrm{pred}}$ is the number of fitted background events and $\sigma_{\textrm{tot}}$ is the total uncertainty (systematic
and statistical, added in quadrature) in the difference of the data events and the fitted number of background events.
}
\label{fig:hh_ss_vr}
\end{figure}

Before examining the data in the SRs, the background-estimation procedures are validated in dedicated validation regions that are disjoint from the SRs and have negligible expected signal contamination.
In the \lephad{} channel, a same-sign region,  requiring the lepton and \tauhadvis{} candidate to have the same electric charge, is used to test the multijet background estimate, while a transverse-mass validation region shown in  Figure~\ref{fig:hh_ss_vr} is defined by $40<m_{\mathrm T}(\ell,\met)<60~\GeV$. It primarily probes the modeling of prompt-lepton backgrounds and events in which a jet is misidentified as a \tauhadvis{} candidate.
In the \hadhad{} channel, the background modeling is tested in same-sign regions, shown in Figure~\ref{fig:hh_ss_vr} and in regions with a reduced azimuthal separation between the two \tauhadvis{} candidates. The interval $1.0<|\Delta\phi(\tauhadvis^{1},\tauhadvis^{2})|<2.1$ tests the extrapolation of the multijet estimate. %
The residual difference observed in a small number of \mttot{} bins of the transverse-mass validation region is used to define additional shape uncertainties assigned to the dominant background component in each category: top-quark production in the $b$-tag category and the data-driven jet-to-\tauhadvis{} background in the $b$-veto category.
Within the assigned uncertainties, good agreement between data and the background prediction is observed in all validation regions.

%
%
%
%
%
%
%


%
%
%
%
%
%

%
\section{Systematic uncertainties}
\label{sec:systematics}

Systematic uncertainties affect the predicted event yields and, where relevant,
the shape of the \mttot{} distributions used in the statistical analysis.  They
are grouped into uncertainties associated with the detector response,
theoretical modeling of the simulated backgrounds, data-driven background
estimates, and signal modeling.  Their effects are evaluated by varying the
corresponding quantities within their uncertainties and repeating the event
selection.  Variations of reconstructed-object momenta are propagated to
\met{} and hence to \mttot{}.  The finite sizes of the simulated samples and of
the data samples used in the background estimates are also taken into account.

\subsection{Experimental uncertainties}
\label{sec:experimental_uncertainties}

The uncertainty in the integrated luminosity is 0.83\% for the Run-2 data set
and 2.0\% for the Run-3 data set~\cite{DAPR-2021-01,ATL-DAPR-PUB-2023-001,ATL-DAPR-PUB-2024-001}.
It affects the normalization of the signal and of all backgrounds estimated
from simulation.  The modeling of pile-up is varied by changing the
reweighting of the distribution of the average number of interactions per
bunch crossing.

Uncertainties associated with hadronically decaying $\tau$-leptons arise from the
energy calibration and from residual differences between data and simulation
in the reconstruction, identification, electron-rejection, and trigger
efficiencies~\cite{ATL-PHYS-PUB-2022-044}.  Separate components account for the
statistical and modeling uncertainties in the in situ energy-scale
calibration and for the extrapolation to high \pt{}, where the available data
constraints are less precise. In the \pt{} range used in the analysis, the average
uncertainties in the \tauhadvis{} energy scale are of 2--4\%.
The identification-efficiency uncertainties
are parameterized as functions of the candidate \pt{} and track multiplicity~\cite{ATL-PHYS-PUB-2019-033,ATL-PHYS-PUB-2022-044,ATLAS-CONF-2017-029},
and are in the range of 3--4\%.

Jet-related uncertainties include the jet energy scale and resolution, the
response to jets of different flavor, the rejection of jets originating from
pile-up, and residual pile-up effects~\cite{JETM-2018-05}.
Uncertainties in the efficiency for identifying jets containing $b$-hadrons,
and in the corresponding mistag rates for charm- and light-flavor jets, are
evaluated for the GN2 working point used in the analysis.  These uncertainties
can alter both the event yield and the migration of events between the $b$-tag
and $b$-veto categories~\cite{ATL-PHYS-PUB-2026-001,FTAG-2023-10,FTAG-2024-07}. The uncertainties related to the identification of jets containing $b$-hadrons
are in the range of 1--3\%.

For electrons and muons, uncertainties in the energy or momentum scale and
resolution, as well as in the trigger, reconstruction, identification, and
isolation efficiencies, are included~\cite{PERF-2017-01,PERF-2015-10}.
The scale and resolution uncertainties of the track-based
soft term entering \met{} are evaluated by applying
scale shifts and resolution smearing to the soft-term
momentum vector~\cite{JETM-2020-03}.  The experimental
uncertainties associated with electrons, muons, and the \met{} soft term have a
smaller effect on the sensitivity than those associated with \tauhadvis{}
candidates and jets.

\subsection{Signal-modeling uncertainties}
\label{sec:signal_uncertainties}

Uncertainties in the acceptance and in the shape of the \mttot{} distribution of the signal
are evaluated separately for ggF and $bbA/H$
production.  They include variations of the renormalization and factorization
scales, the parton distribution functions, initial- and final-state radiation,
and the modeling of multiple-parton interactions.  The resulting variations
are combined into mass-dependent shape uncertainties and interpolated between
the generated mass points.  Their magnitude depends on the production mode,
final state, and event category.  It is typically a few percent in the
$b$-tag categories and 10--15\% in the $b$-veto categories.

When deriving the cross-section upper limits, %
uncertainties in the predicted signal production cross sections and branching fractions are not included.
Only uncertainties that affect the signal acceptance and the shape of the  \mttot{} variable  are included in those fits.

\subsection{Background-modeling uncertainties}
\label{sec:background_modelling_uncertainties}

Theoretical uncertainties are assigned to backgrounds estimated using
simulation.  For $\DYtautau$ production, variations of the
renormalization and factorization scales, the parton distribution functions
and $\alpha_{\mathrm{s}}$, and the matrix-element--parton-shower matching and
resummation parameters are considered. %
The scale
uncertainty is obtained from the envelope of variations in which the two
scales are changed by factors of two and one half relative to their nominal
values.  These variations affect both the normalization and the \mttot{} shape,
particularly in the high-mass tail. The magnitude of these uncertainties in the event yields
is in the range of 2--4\% as a function of \mttot{}.

For $t\bar t$ production, uncertainties due to the choice of parton
distribution functions, the renormalization and factorization scales, and the
modeling of initial- and final-state radiation are included. %
The matching uncertainty is probed through variations of the \hdamp parameter, which controls the
transverse momentum of the first emission in the \POWHEG matching, and of the \pthard setting, which
governs the scale at which the parton shower is matched to the matrix-element emission.
Alternative samples
are used to assess the dependence on the matrix-element generator and the
parton-shower and hadronization model. \HERWIG[7]~\cite{Bahr:2008pv,Bellm:2015jjp,Bellm:2019zci} is
used as an alternative parton shower in place of \PYTHIA[8]. Among these sources of systematic uncertainties,
the parton-shower uncertainty can be
relatively large and reach values of up to 20--30\% in the $b$-tag categories at low values of
\mttot.
A further uncertainty arises from the modeling of the interference between $tW$ and \ttbar{} production. It is evaluated by comparing
the nominal diagram-removal scheme with an alternative diagram-subtraction scheme~\cite{Frixione:2008yi} and it is found to be negligible.
The same sources are propagated to the subtraction of top-quark events from the
data regions used to estimate backgrounds with jets misidentified as
\tauhadvis{} candidates.  Cross-section and modeling uncertainties are also
assigned to the smaller simulated backgrounds, including single-top-quark and
diboson production.

The uncertainties associated with the data-driven background estimates consider several sources of uncertainty.
The statistical uncertainties in the data and in the simulated contributions subtracted from the fake-factor regions are propagated to the corresponding background predictions.
Additional uncertainties account for the modeling and normalization of the subtracted processes containing prompt leptons or genuine \tauhadvis{} candidates, the finite precision of the fake-factor parameterizations, and their extrapolation from the measurement regions to the signal regions.
For the \lephad{} jet-to-\tauhadvis{} estimate,
the parton-shower uncertainty of top-quark events is relevant in parts of the $b$-tag parameterization with narrow jets. %
In the \lephad{} channel, separate uncertainties are assigned to the multijet
and non-multijet components and to variations of the jet composition. These uncertainties are in the range of 10--30\%.
In the \hadhad{} channel, uncertainties in the multijet fake factors include their statistical precision, the subtraction of
processes containing genuine \tauhadvis{} candidates, and differences between
the measurement and application regions and their magnitude is typically in the range of 15--30\%.
For the \hadhad{} fake factors, variations of the genuine-\tauhadvis{} contamination in the measurement regions are found to be covered by the statistical uncertainty.

For the $b$-associated production, the dominant systematic uncertainties arise from the uncertainties related to the  modeling of the $t\bar t$ and  $\DYtautau$ processes. In the case of the ggF production, the main systematic uncertainties are related to the identification efficiency of the $\tauhadvis$ candidate and the modeling of the  $\DYtautau$ process.


%

%
\section{Results}
\label{sec:results}
The compatibility of the data with the background prediction is assessed with a simultaneous fit to the \mttot{} distributions in the signal regions defined in Section~\ref{sec:selection}.
The statistical model and the fit procedure are described in
Section~\ref{sec:statistics}, and the fitted distributions are compared with the data in Section~\ref{sec:fit_results}.
The results are then interpreted in two ways: as upper limits on the production cross section times branching fraction of a narrow-width neutral spin-0 resonance decaying into a pair of $\tau$-leptons (Section~\ref{sec:cross_section_limits}), and as constraints on the parameter space of MSSM benchmark scenarios (Section~\ref{sec:mssm_interpretation}).

\subsection{Statistical analysis}
\label{sec:statistics}

All systematic uncertainties described in Section~\ref{sec:systematics} are
included in the statistical analysis.  The $\ehad$, $\muhad$,
and $\hadhad$ final states, as well as the $b$-tag and $b$-veto categories
are combined in a simultaneous binned maximum-likelihood fit.
For each of the Run-2 and Run-3 data sets, the fit employs the \mttot{}
distributions in the $b$-tag and $b$-veto signal regions, for a total of twelve signal
regions.
A separate likelihood is constructed for each Higgs-boson mass and production
hypothesis.
The binning is optimized independently for each region to retain sensitivity
while ensuring that the statistical uncertainty in the background estimate is less than 20\% in every bin.
Small statistical fluctuations in the templates describing systematic
variations are reduced with a smoothing procedure before they are used in the
fit~\cite{TRExFitter}.

The likelihood is the product of Poisson probability terms for the numbers of
events in the individual \mttot{} bins.
Systematic uncertainties are represented by nuisance parameters, constrained
by Gaussian probability density functions~\cite{Pinto:2023yob}.
Correlations of the nuisance parameters between channels, event categories,
and data-taking periods are retained where they arise from a common source.
The parameter of interest is the signal strength $\mu$, defined as the ratio of
the fitted signal yield to the yield predicted for the signal hypothesis under
consideration.
Thus, $\mu=0$ corresponds to the background-only hypothesis and $\mu=1$ to the
nominal signal value. %

The compatibility of the data with the background-only hypothesis is quantified
using the local $p_0$ value obtained from the profile-likelihood-ratio test
statistic~\cite{Cowan:2010js}.
Upper limits are set at the 95\% confidence level (CL), using the modified frequentist $\mathrm{CL}_{\mathrm{s}}$ prescription~\cite{Read:2002hq}, with
the profile likelihood ratio as the test statistic.
The asymptotic approximation is used to derive the distributions of the test
statistic.
The validity of this approximation is checked with
pseudo-experiments, and the difference is found to be typically smaller than 10\% of the
size of the $\pm1\sigma$ variation, including for the highest mass hypotheses,
where the expected number of background events is small.

For production cross-section limits, the $b$-tag and $b$-veto categories are fitted jointly, while
the Run-2 and Run-3 data sets are fitted separately.
The two data sets are combined for the MSSM interpretations, for which the
relative signal yields at $\sqrt{s}=13$ and 13.6~\TeV{} are fixed by the model
prediction.

\subsection{Fit results}
\label{sec:fit_results}

\enlargethispage{2\baselineskip}

\begin{figure}[htbp]
\centering
\subfloat[]{
\includegraphics[width=0.36\textwidth,trim=0pt 10pt 0pt 20pt,clip]{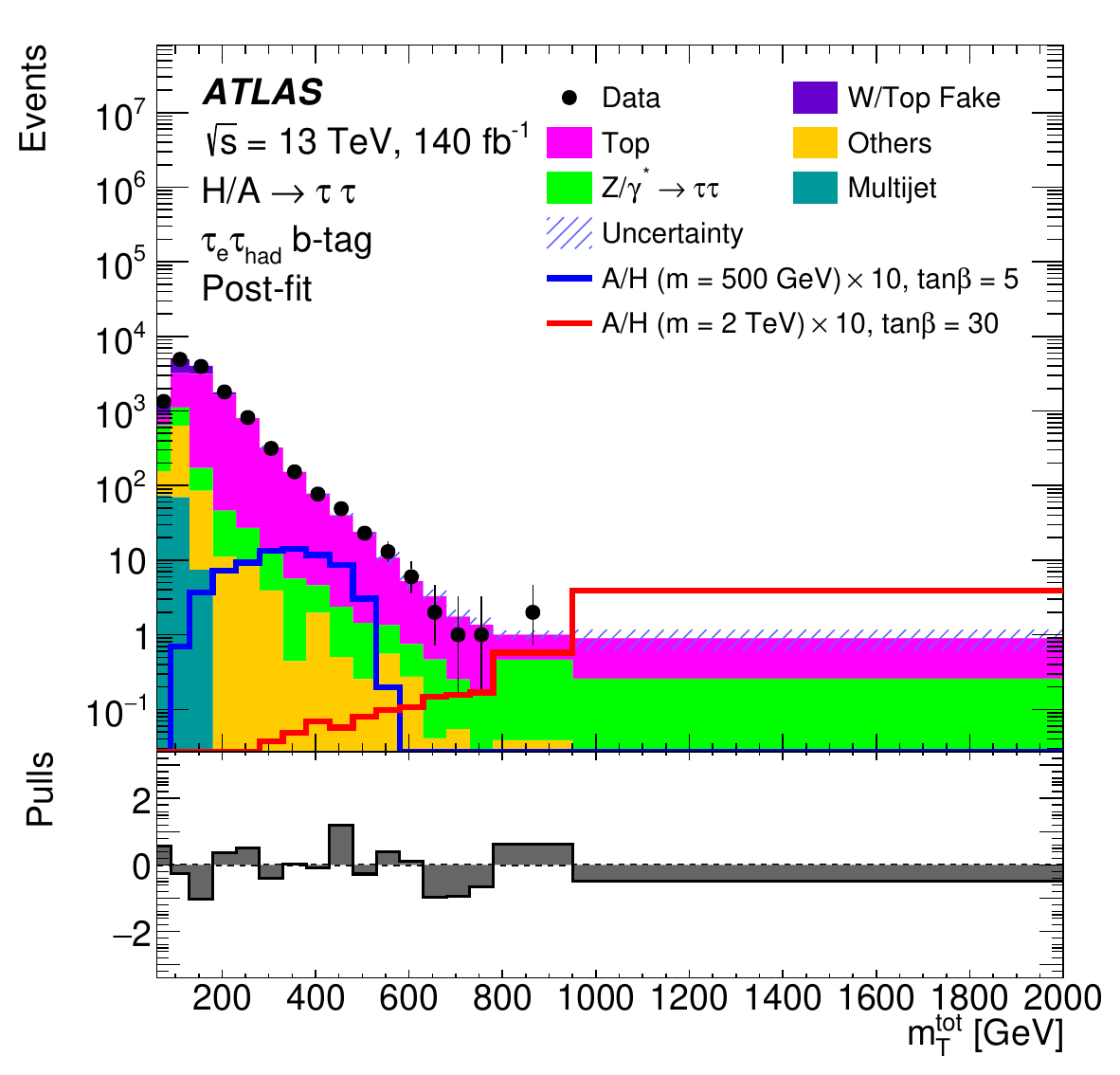}
\label{fig:postfit_btag_ehad_run2}}
\subfloat[]{
\includegraphics[width=0.36\textwidth,trim=0pt 10pt 0pt 20pt,clip]{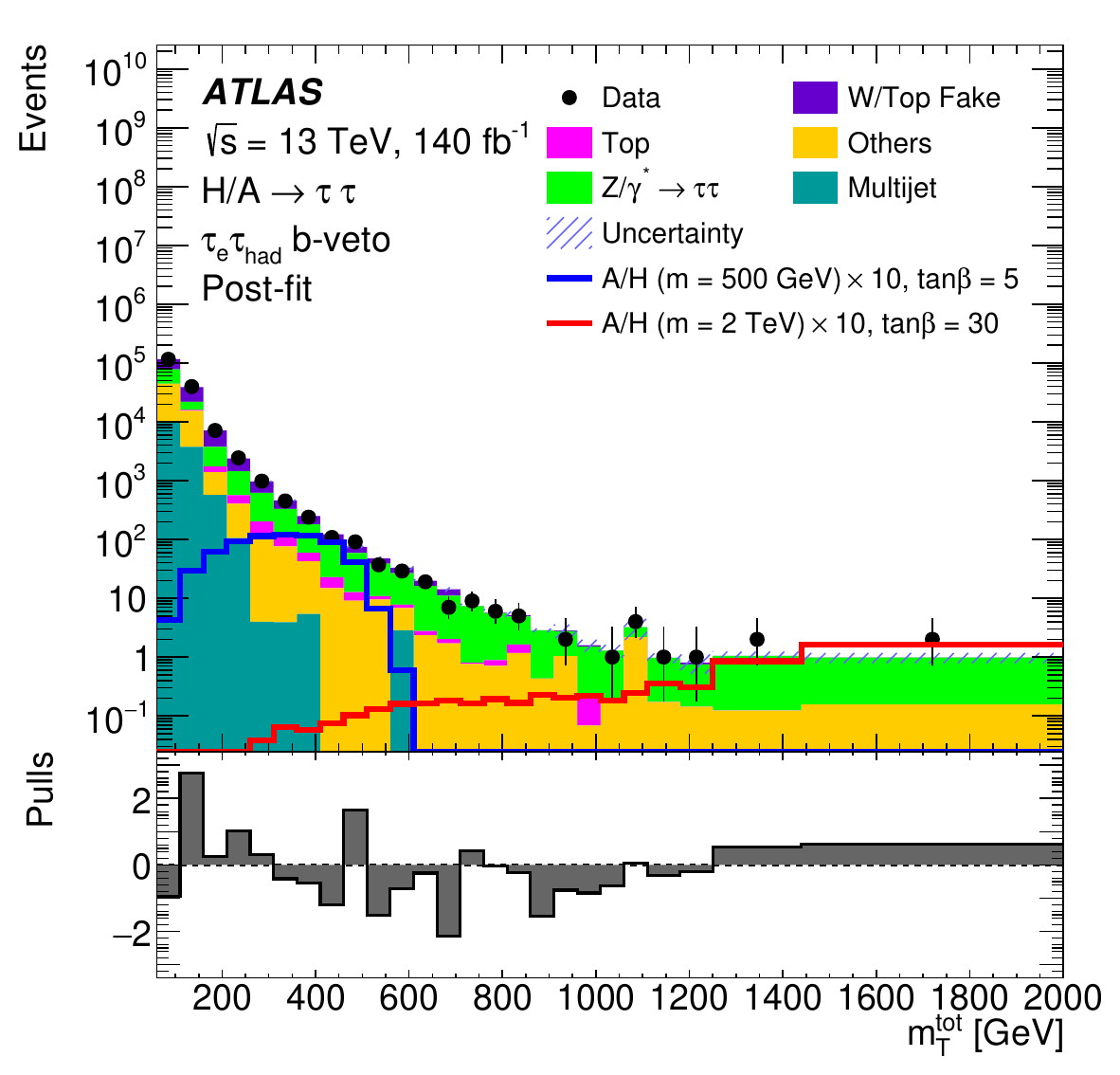}
\label{fig:postfit_bveto_ehad_run2}}
\\
\subfloat[]{
\includegraphics[width=0.36\textwidth,trim=0pt 10pt 0pt 20pt,clip]{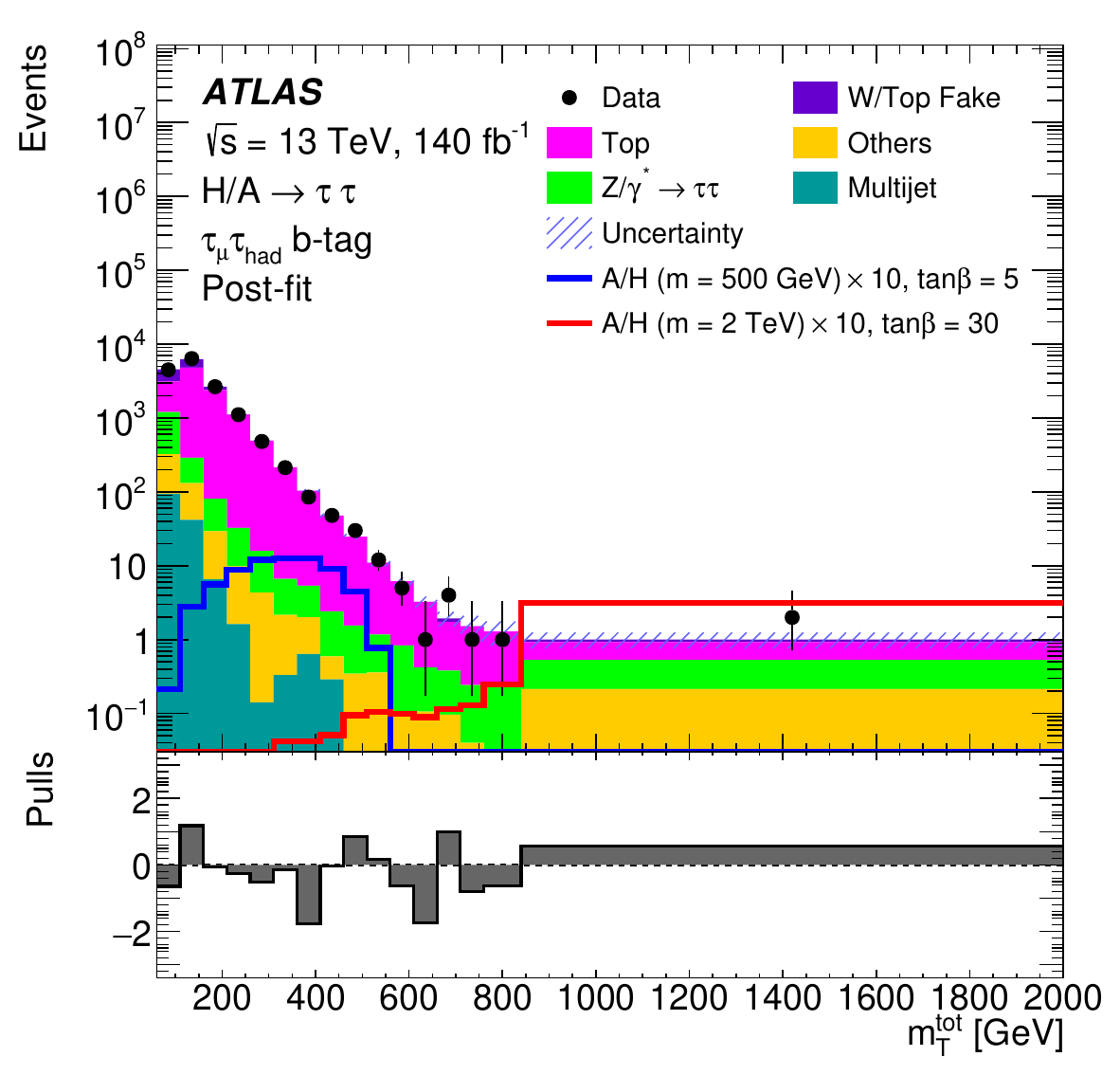}
\label{fig:postfit_btag_muhad_run2}}
\subfloat[]{
\includegraphics[width=0.36\textwidth,trim=0pt 10pt 0pt 20pt,clip]{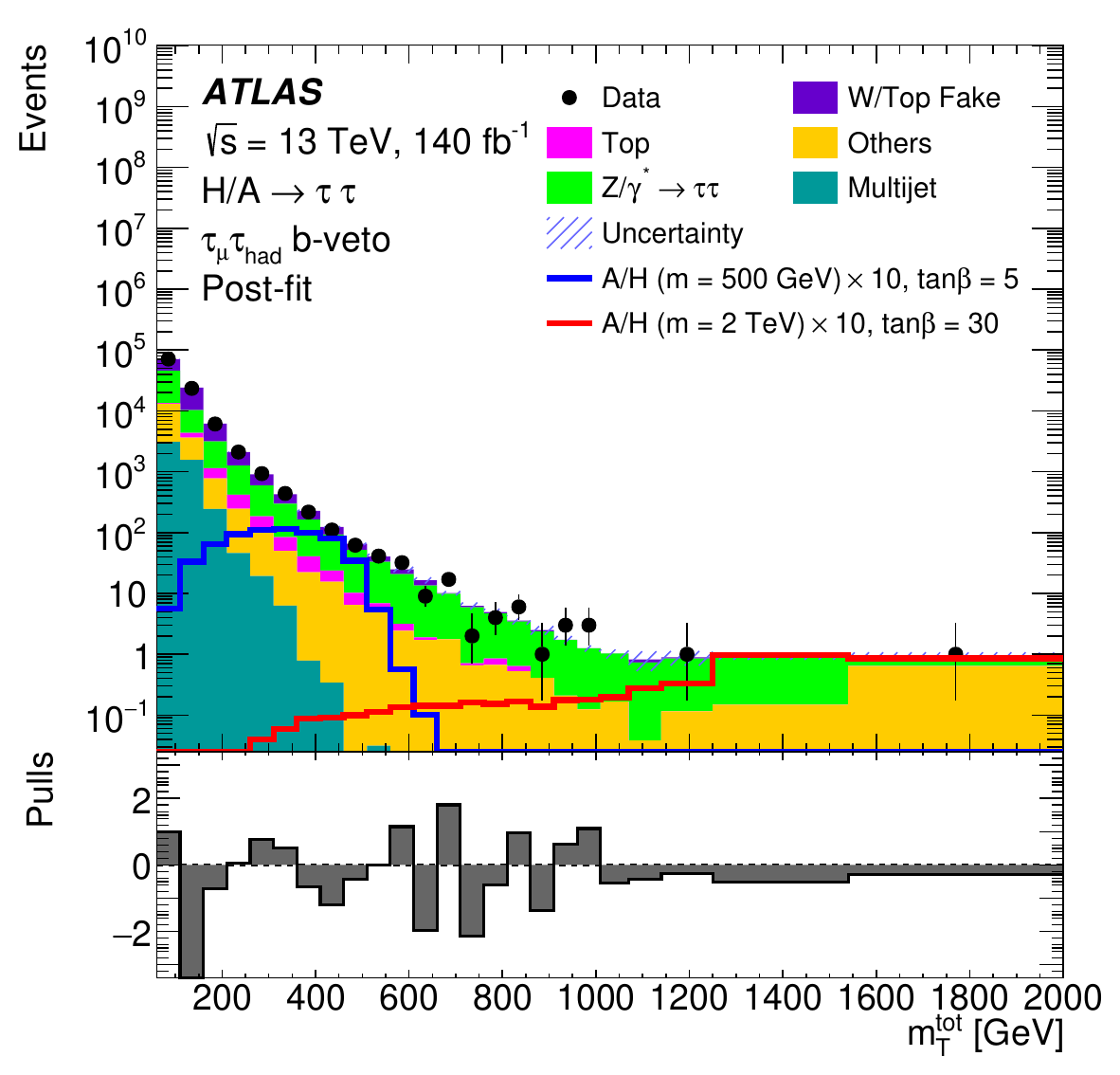}
\label{fig:postfit_bveto_muhad_run2}}
\\
\subfloat[]{
\includegraphics[width=0.36\textwidth,trim=0pt 10pt 0pt 20pt,clip]{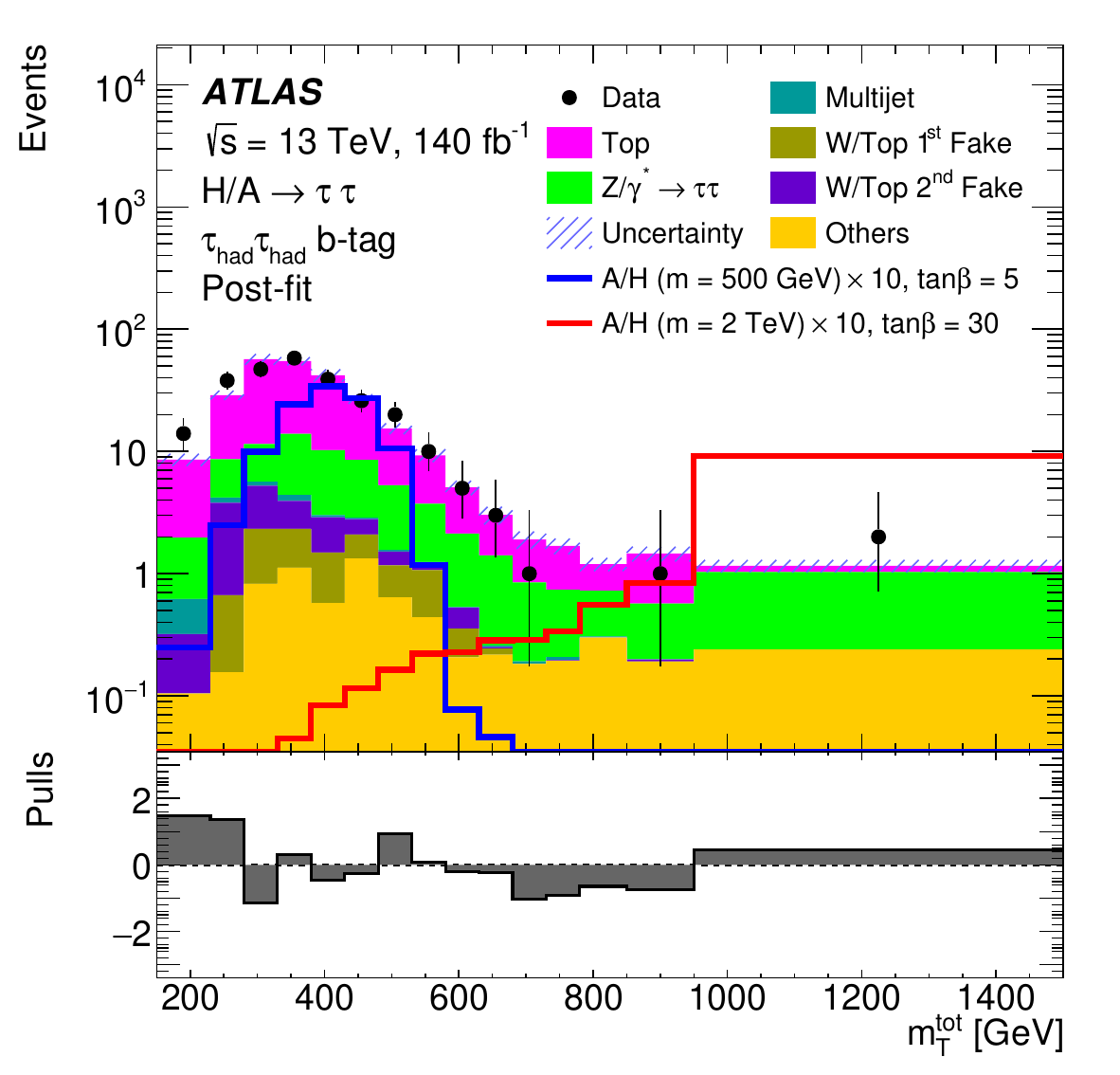}
\label{fig:postfit_btag_hadhad_run2}}
\subfloat[]{
\includegraphics[width=0.36\textwidth,trim=0pt 10pt 0pt 20pt,clip]{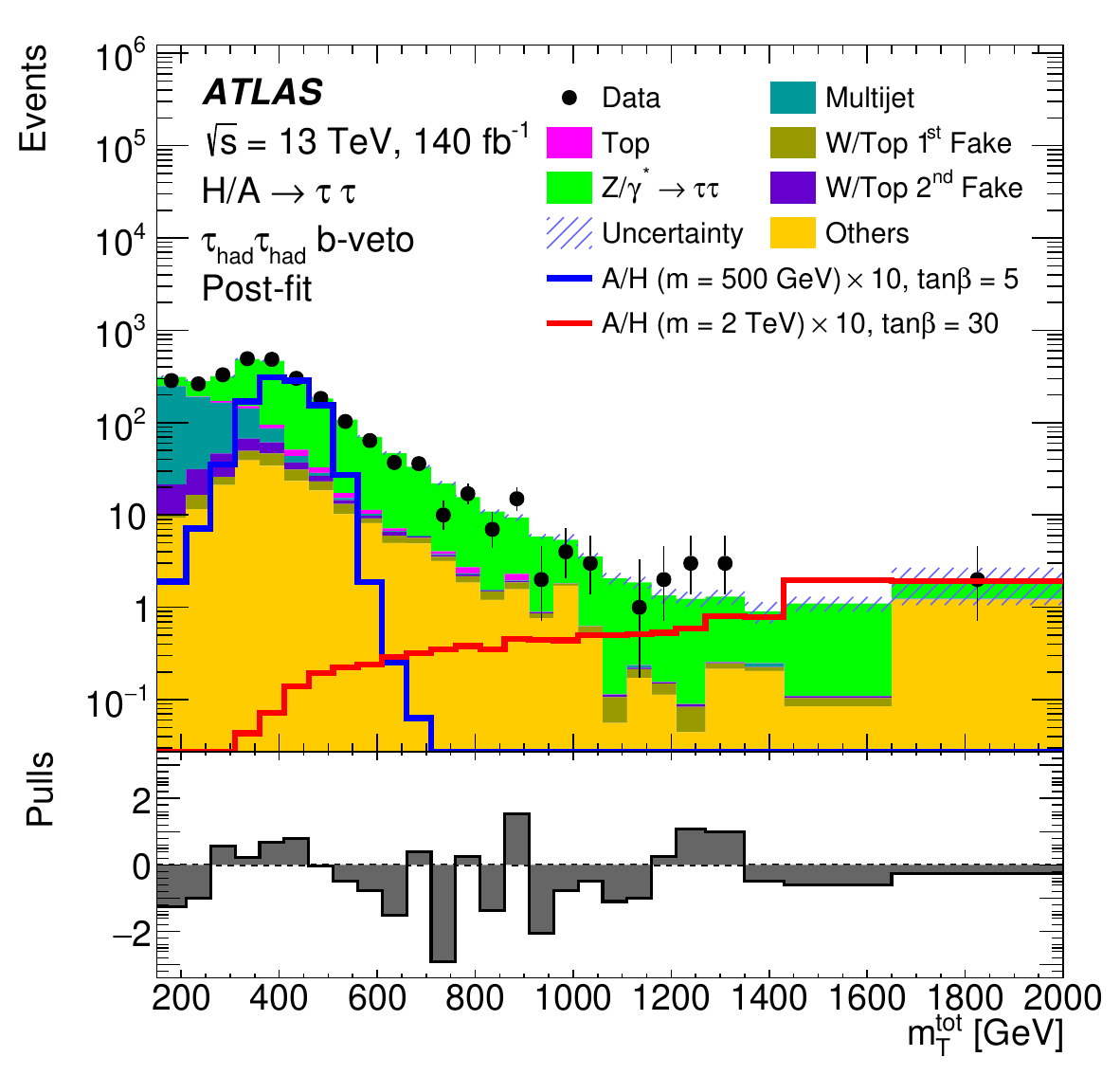}
\label{fig:postfit_bveto_hadhad_run2}}
\caption{Post-fit \mttot{} distributions in the Run-2 signal regions for the
(a) $b$-tag $\tau_{e}\tau_{\text{had}}$, (b) $b$-veto $\tau_{e}\tau_{\text{had}}$, (c) $b$-tag $\tau_{\mu}\tau_{\text{had}}$, (d) $b$-veto $\tau_{\mu}\tau_{\text{had}}$, (e)  $b$-tag  $\tau_{\text{had}}\tau_{\text{had}}$, (f) $b$-veto  $\tau_{\text{had}}\tau_{\text{had}}$ categories.
They are separated into (left column) $b$-tag and (right column) $b$-veto categories. The background predictions
and their uncertainties are obtained from a simultaneous fit under the
background-only hypothesis. Representative signal distributions are
superimposed. They are normalized according to the $M_{h}^{\text{125}}$ scenario predictions and scaled by a factor of ten. Both ggF and $bbA/H$
production modes are considered.
The overflow  is included in the final bin.
The meaning of the background processes in the legends and the pulls of the lower panels are defined in Figure~\ref{fig:hh_ss_vr}.
}
\label{fig:postfit_run2}
\end{figure}

\begin{figure}[htbp]
\centering
\subfloat[]{
\includegraphics[width=0.36\textwidth]{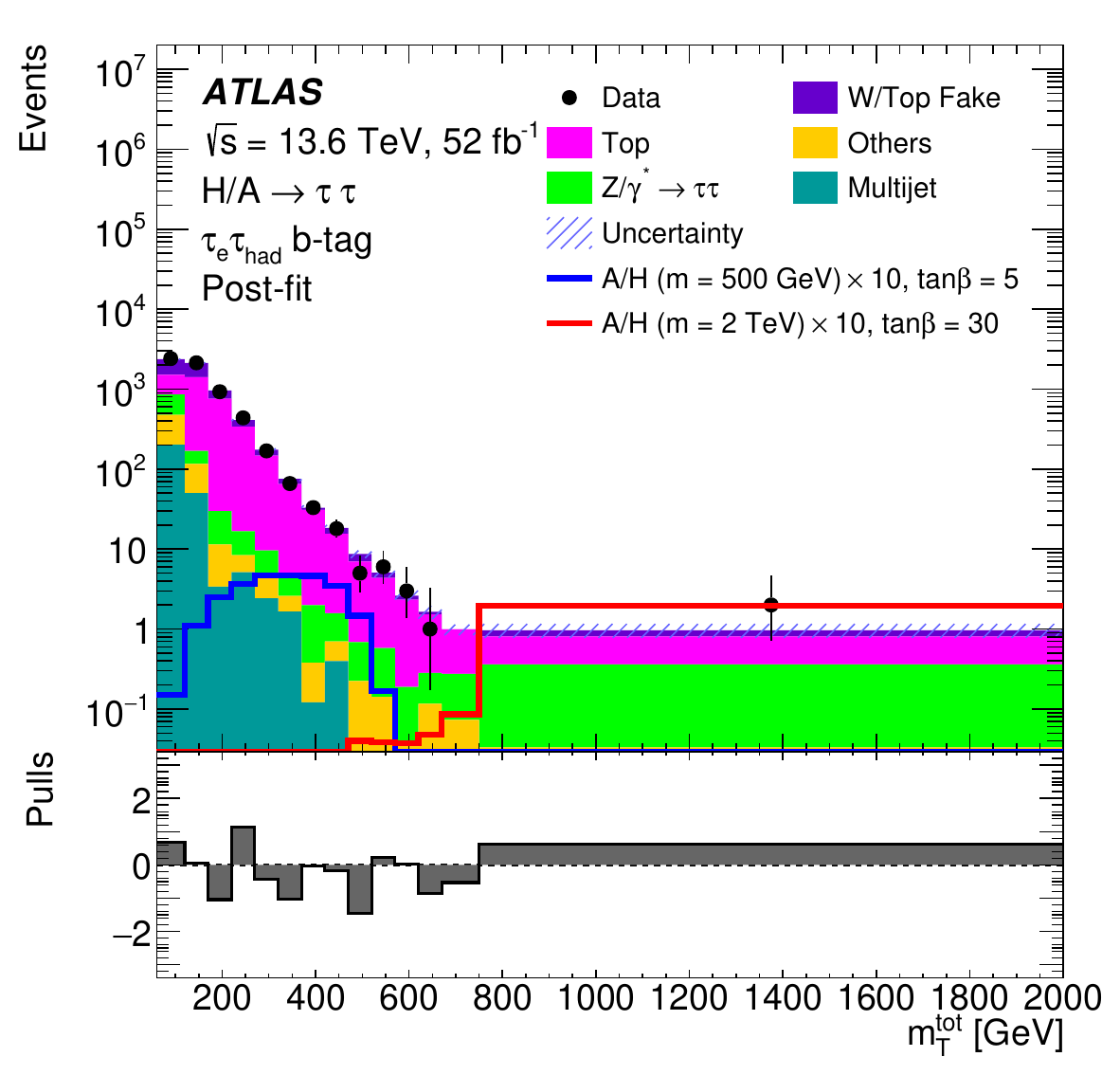}
\label{fig:postfit_btag_ehad_run3}}
\subfloat[]{
\includegraphics[width=0.36\textwidth]{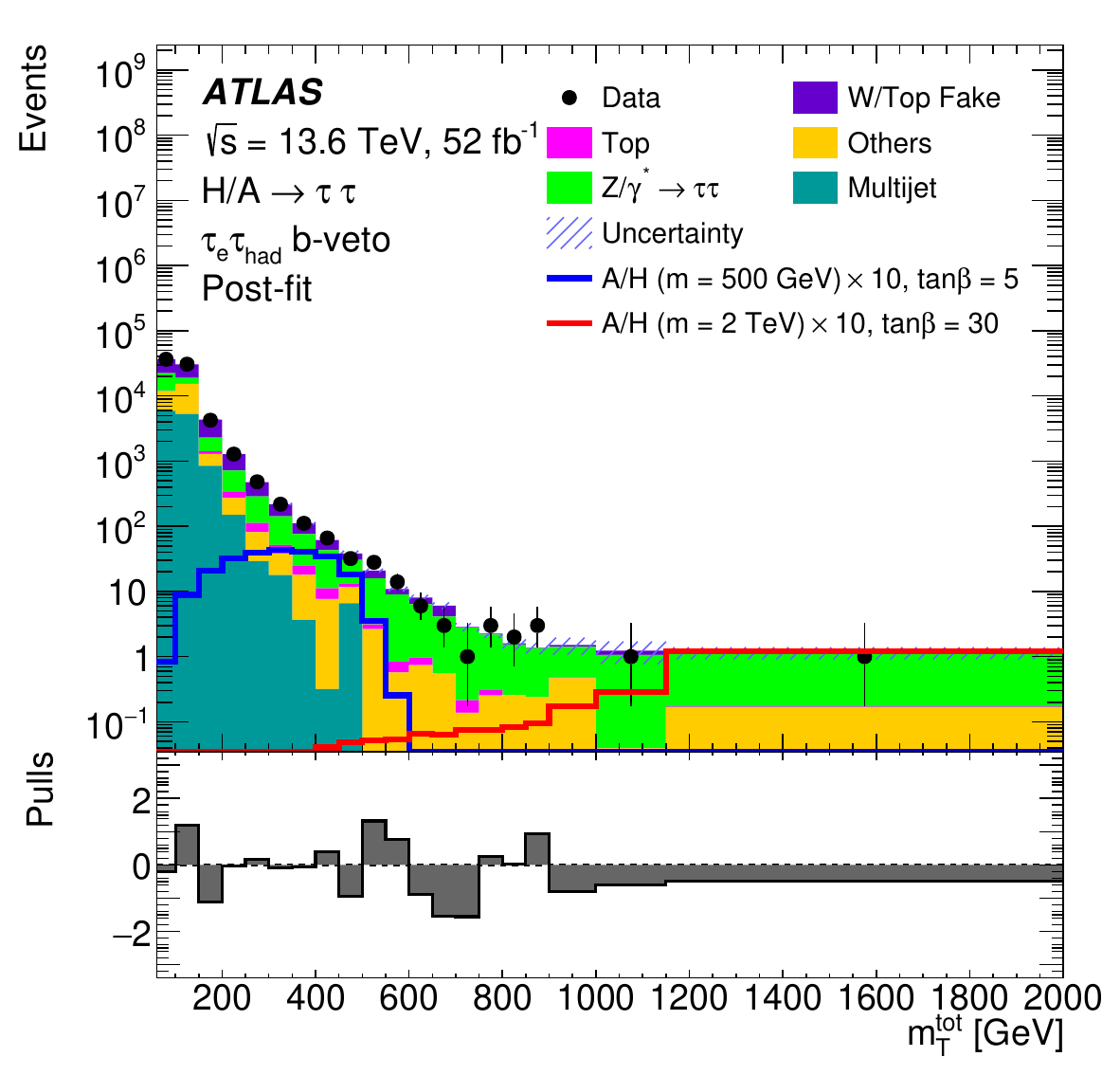}
\label{fig:postfit_bveto_ehad_run3}}
\\
\subfloat[]{
\includegraphics[width=0.36\textwidth]{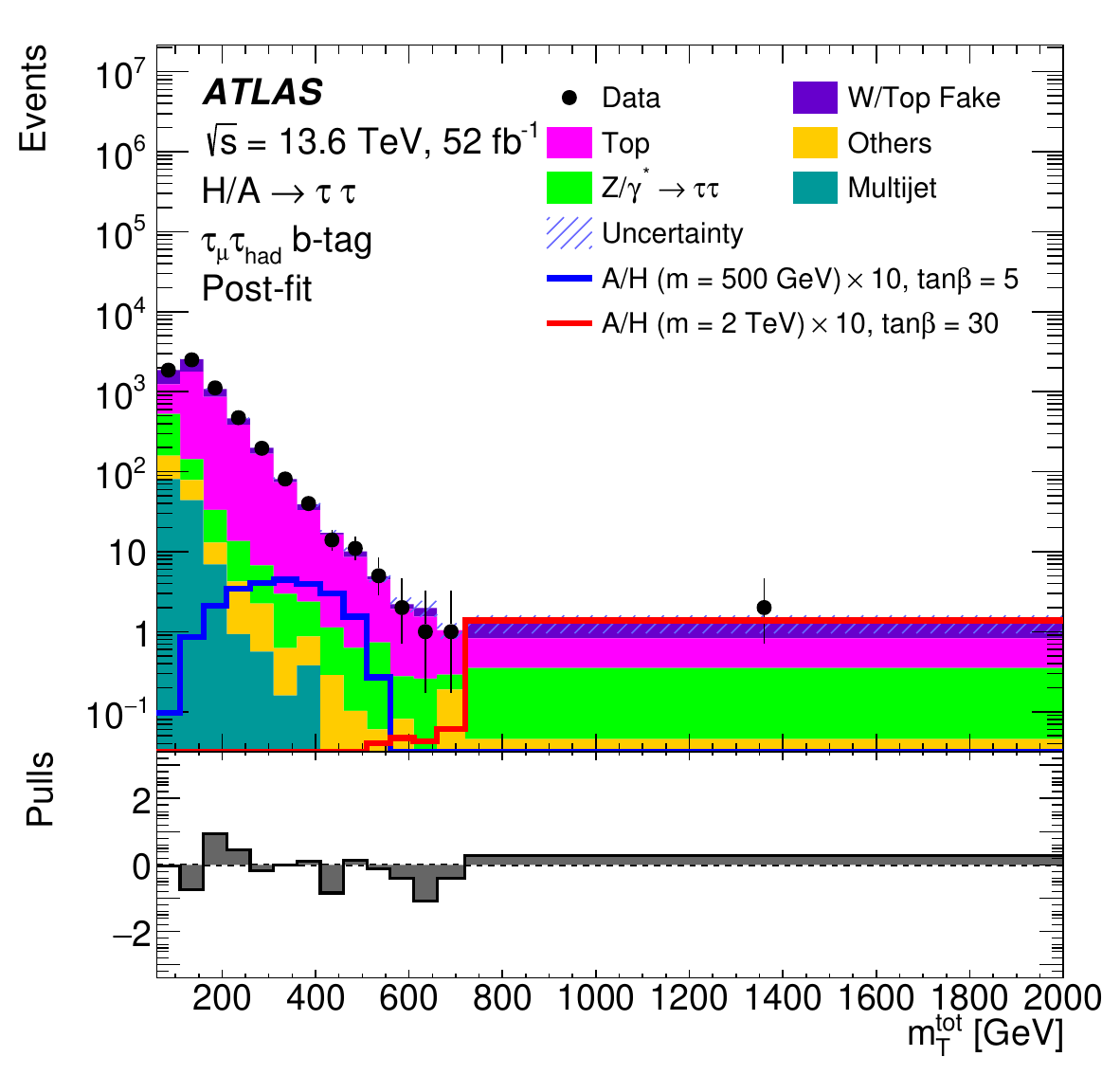}
\label{fig:postfit_btag_muhad_run3}}
\subfloat[]{
\includegraphics[width=0.36\textwidth]{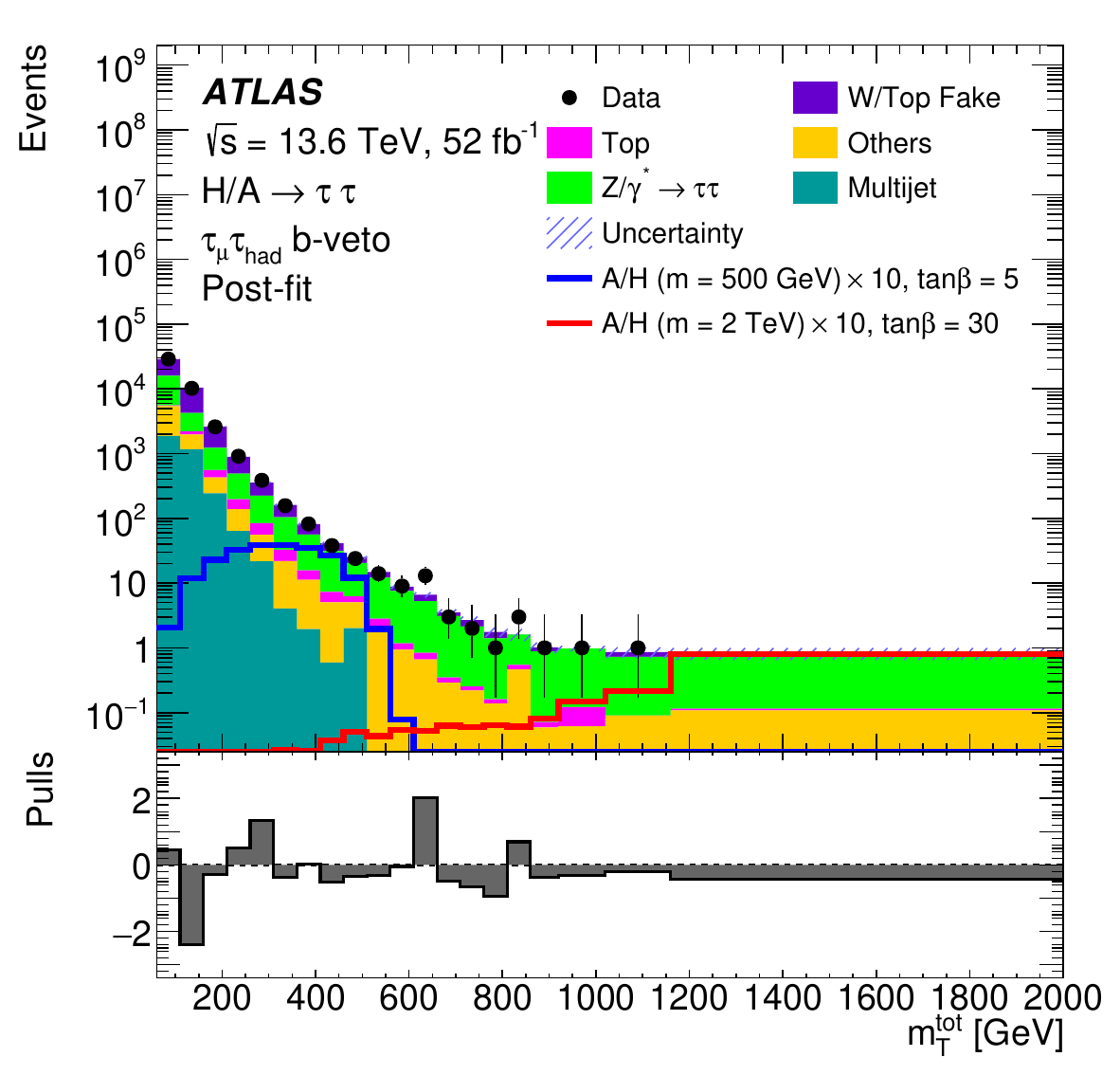}
\label{fig:postfit_bveto_muhad_run3}}
\\
\subfloat[]{
\includegraphics[width=0.36\textwidth]{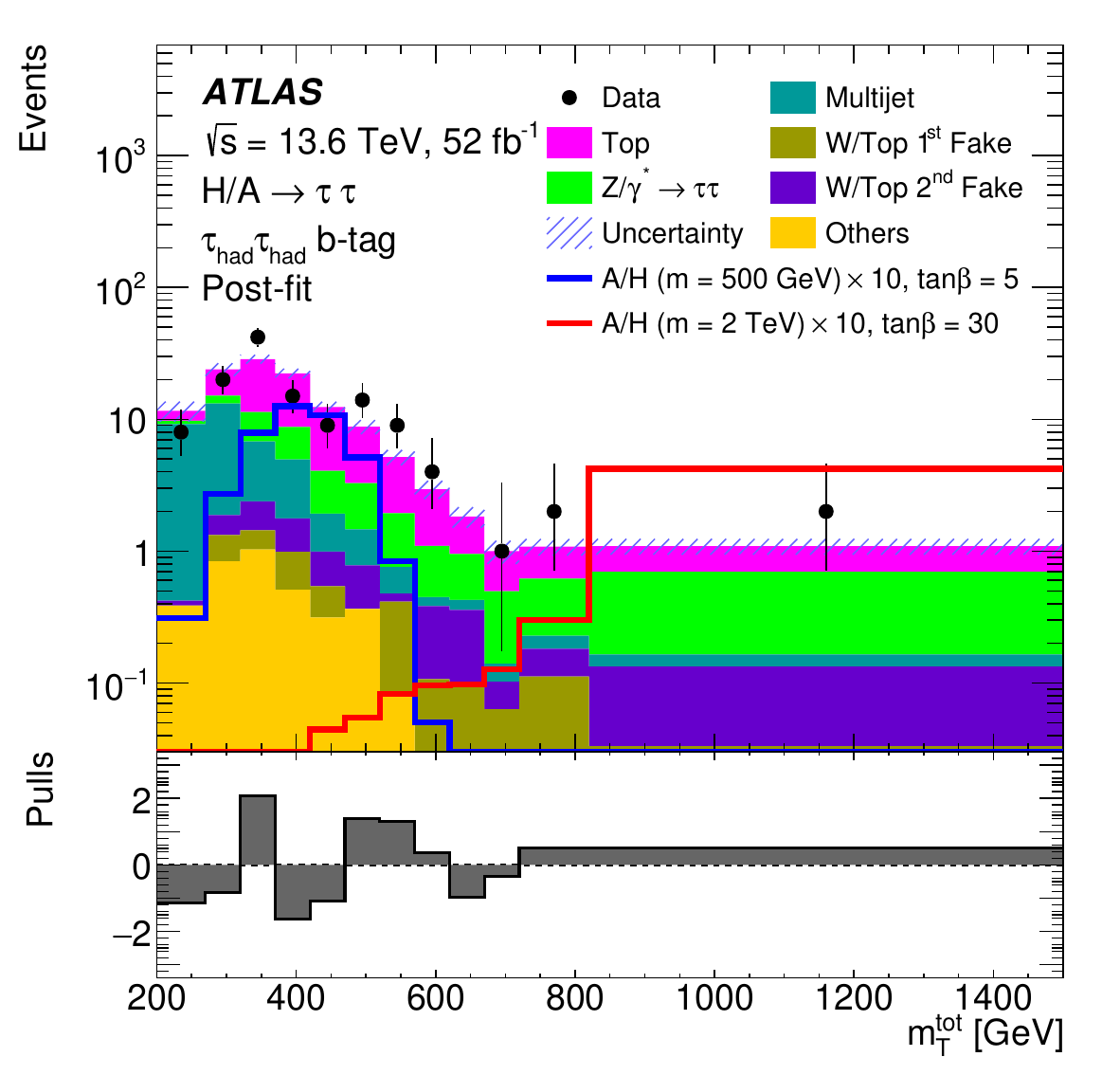}
\label{fig:postfit_btag_hadhad_run3}}
\subfloat[]{
\includegraphics[width=0.36\textwidth]{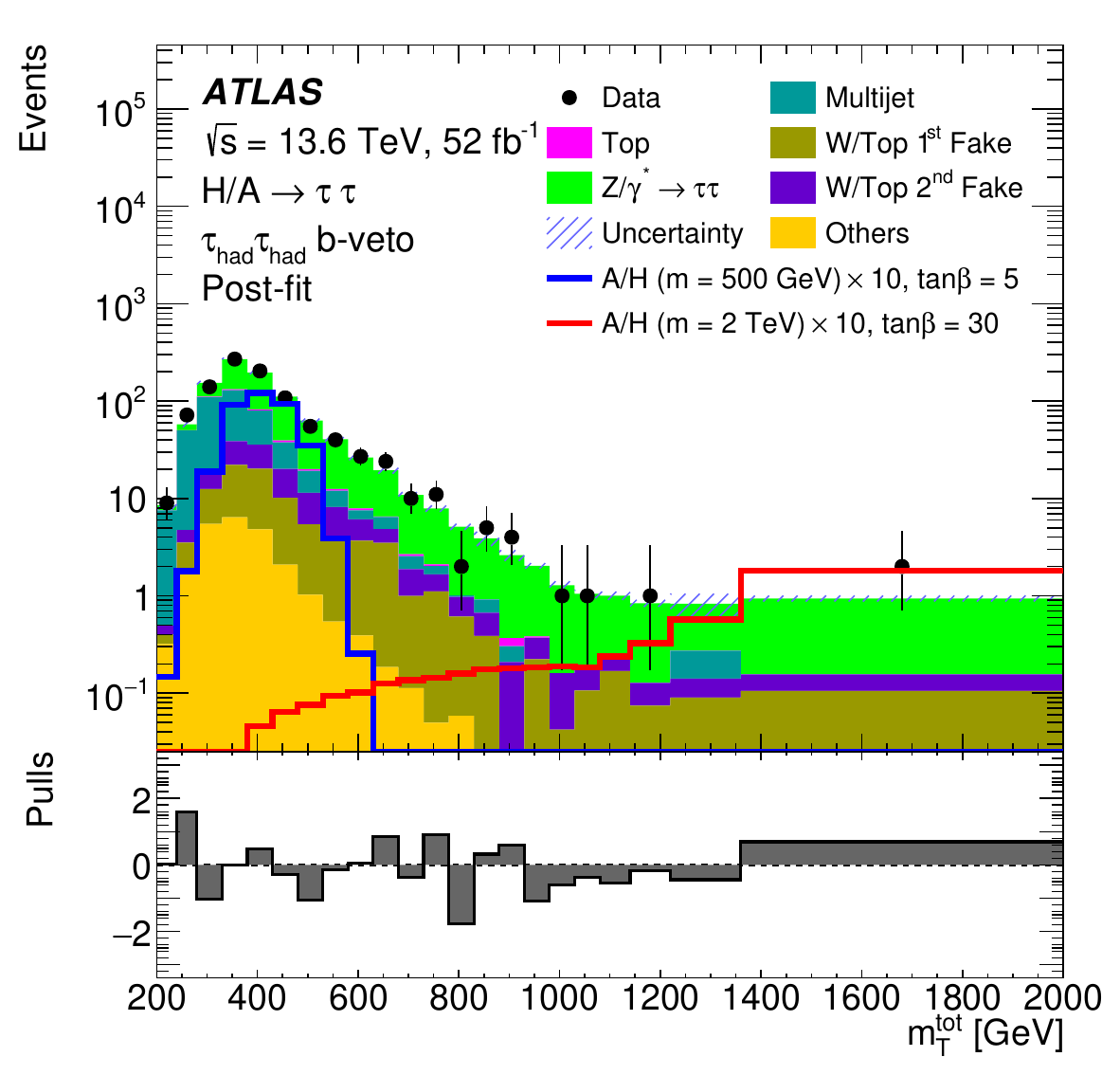}
\label{fig:postfit_bveto_hadhad_run3}}
\caption{Post-fit \mttot{} distributions in the Run-3 signal regions for the
(a) $b$-tag $\tau_{e}\tau_{\text{had}}$, (b) $b$-veto $\tau_{e}\tau_{\text{had}}$, (c) $b$-tag $\tau_{\mu}\tau_{\text{had}}$, (d) $b$-veto $\tau_{\mu}\tau_{\text{had}}$, (e)  $b$-tag $\tau_{\text{had}}\tau_{\text{had}}$, (f) $b$-veto $\tau_{\text{had}}\tau_{\text{had}}$ categories.
The background predictions
and their uncertainties are obtained from a simultaneous fit under the
background-only hypothesis. Representative signal distributions are
superimposed. They are normalized according to the  $M_{h}^{\text{125}}$ scenario predictions and scaled by a factor ten.  Both ggF and $bbA/H$
production modes are considered.
The overflow is included in the final bin. The meaning of the background processes in the legends and the pulls of the lower panels are defined in Figure~\ref{fig:hh_ss_vr}.
}
\label{fig:postfit_run3}
\end{figure}

The \mttot{} distributions obtained from background-only fits to the Run-2 and
Run-3 data are shown in Figures~\ref{fig:postfit_run2} and~\ref{fig:postfit_run3}, respectively.
The fitted background predictions describe the data within the associated
uncertainties in all channels and event categories.
No significant excess over the Standard Model expectation is observed.

\subsection{Limits on a narrow-width spin-0 resonance}
\label{sec:cross_section_limits}

Since no significant excess is observed, upper limits are set on the production
cross section of a neutral spin-0 boson, denoted by $\phi$, multiplied by
the branching fraction for $\phi\to\tau\tau$.
Here, $\phi$ represents a single hypothetical resonance, whereas the MSSM interpretation
includes contributions from both the $H$ and $A$ bosons.
The limits are obtained for masses between 200~\GeV{} and 3~\TeV{} for a narrow-width spin-0 resonance.
For $m_\phi$ values below (above) $400~\GeV$, the channel with the highest sensitivity is the $\lephad$ ($\hadhad$) channel.

\begin{figure}[tbp]
\centering
\subfloat[]{
\includegraphics[width=0.47\textwidth]{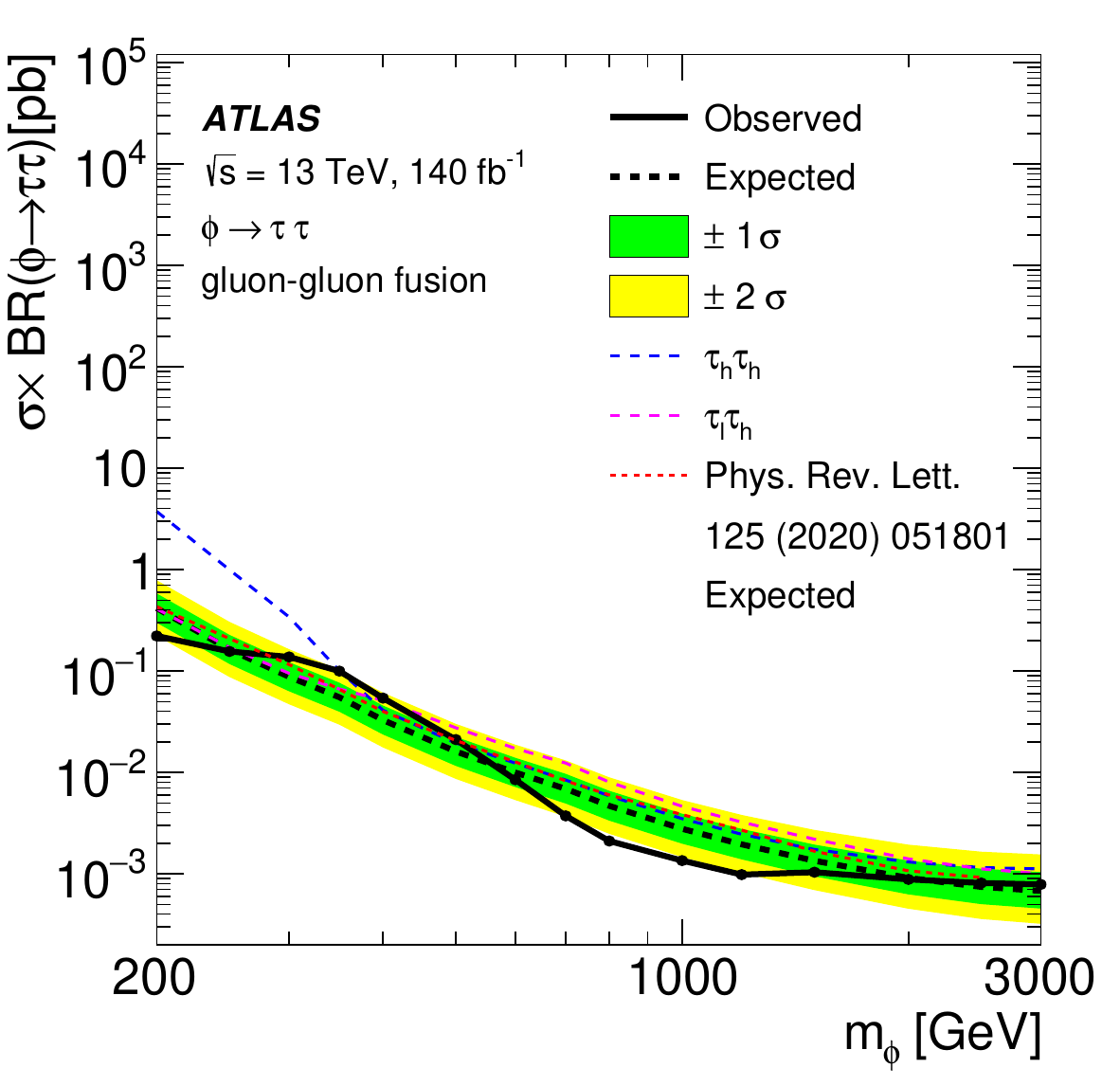}
\label{fig:limit_ggf_run2}}
\hfill
\subfloat[]{
\includegraphics[width=0.47\textwidth]{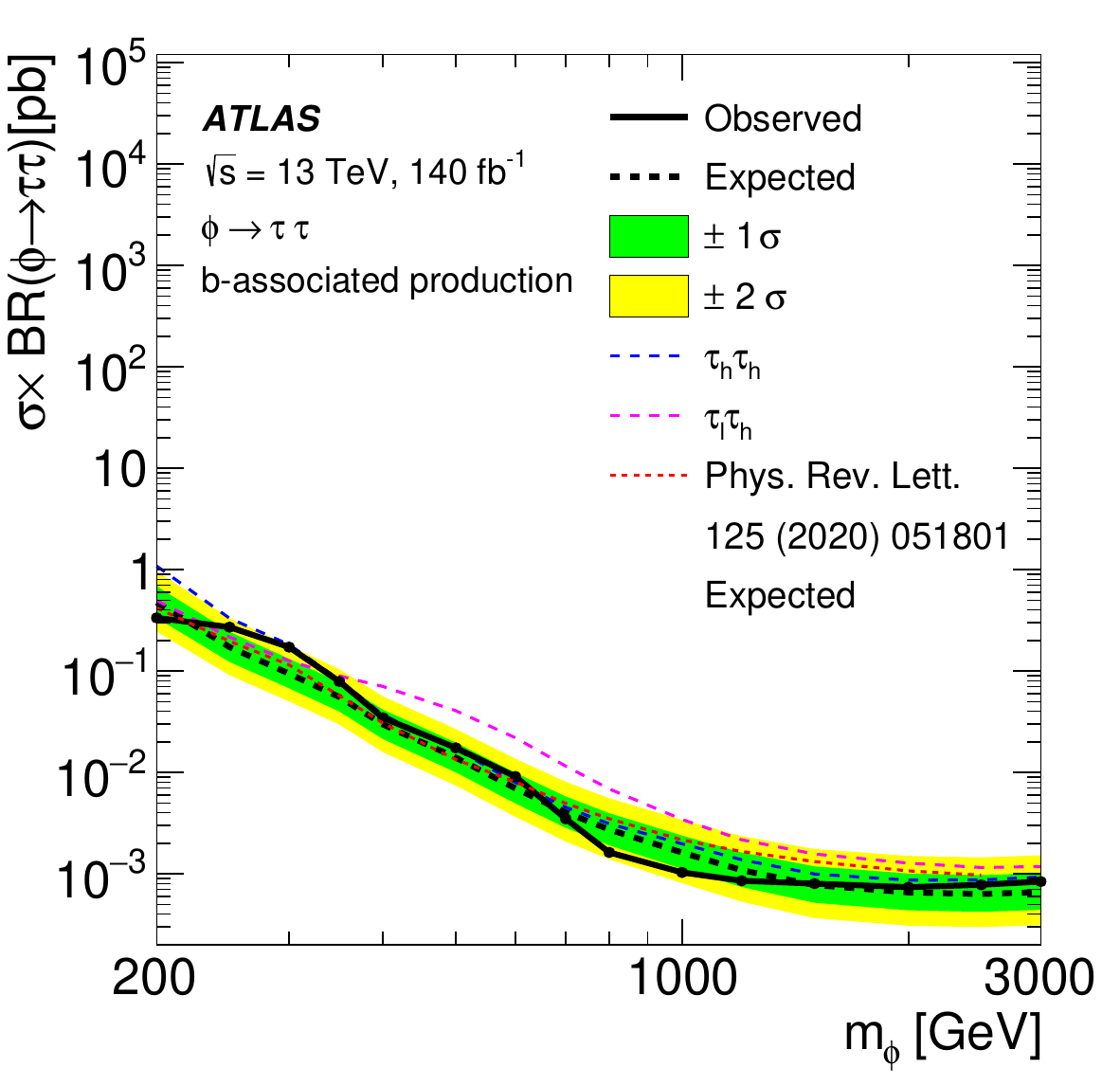}
\label{fig:limit_bbh_run2}}
\\
\subfloat[]{
\includegraphics[width=0.47\textwidth]{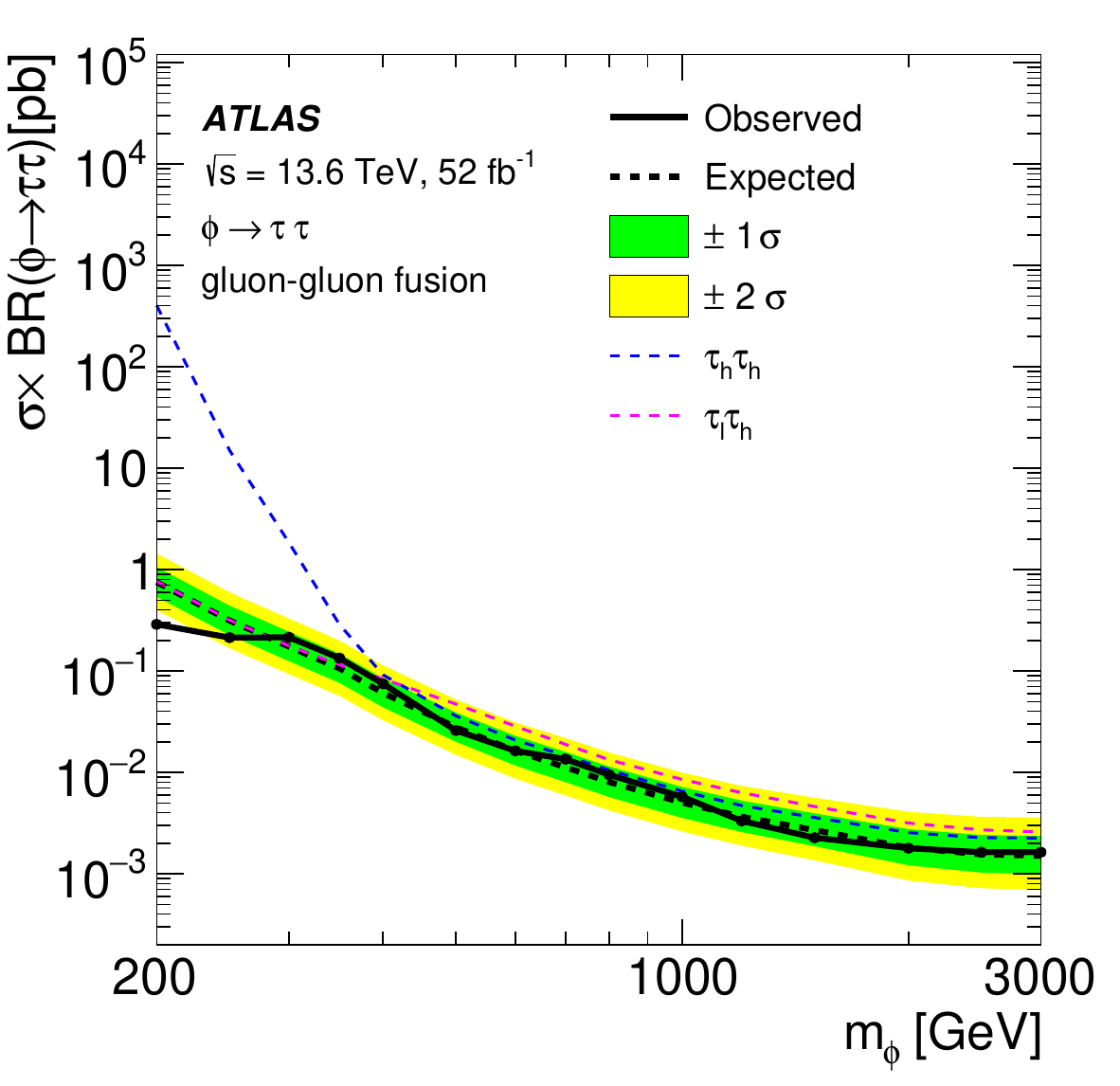}
\label{fig:limit_ggf_run3}}
\hfill
\subfloat[]{
\includegraphics[width=0.47\textwidth]{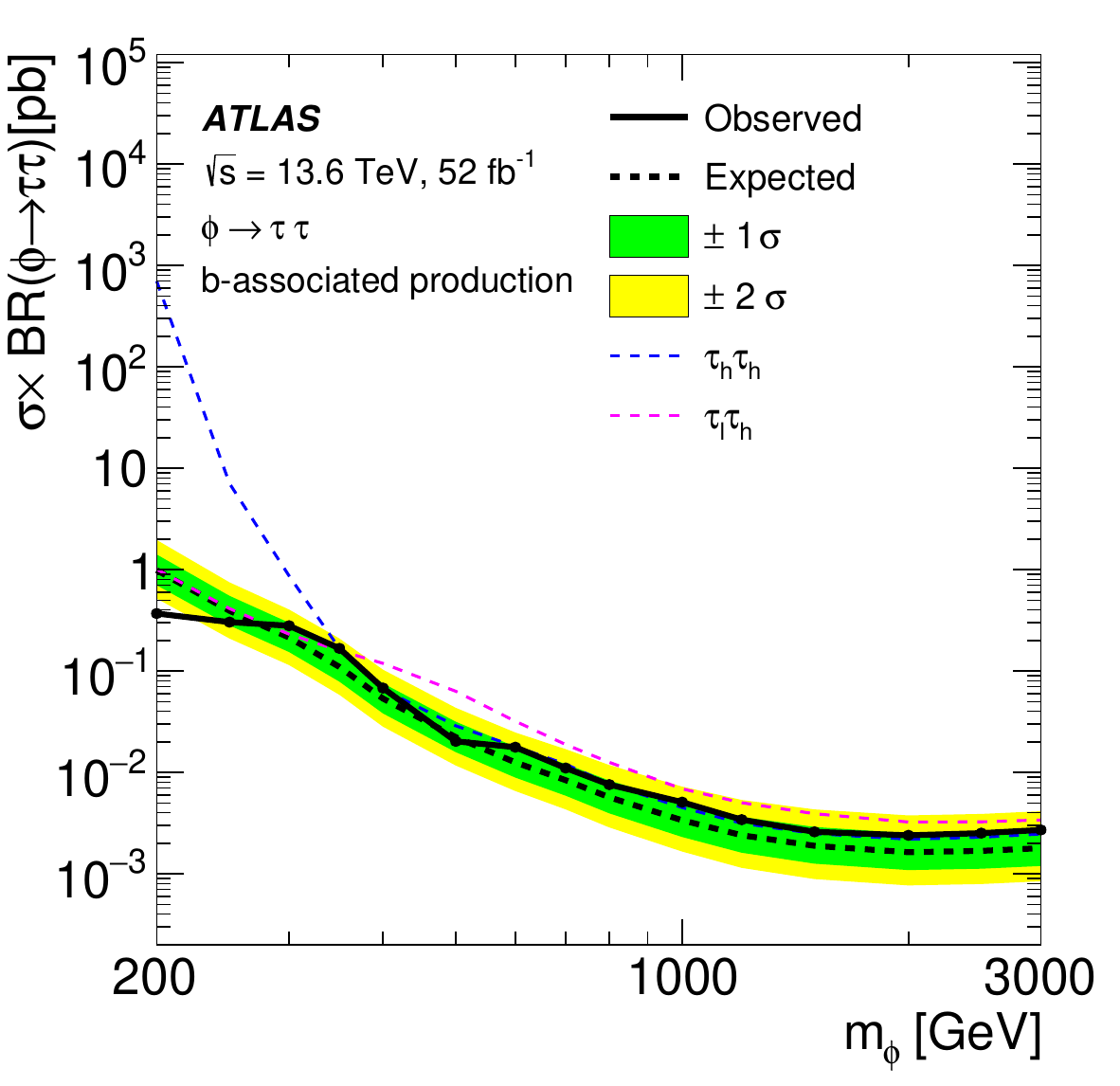}
\label{fig:limit_bbh_run3}}
\caption{Observed and expected 95\% CL upper limits on the production cross
section times the branching fraction for $\phi\to\tau\tau$, as a function of
the resonance mass, for (a) ggF production with  $\sqrt{s}=13~\TeV$ data, (b) $bb\phi$ production with  $\sqrt{s}=13~\TeV$ data,
(c)  ggF production with  $\sqrt{s}=13.6~\TeV$ data, (d) ) $bb\phi$ production with $\sqrt{s}=13.6~\TeV$ data.
The limits are obtained from the statistical
combination of the $\tau_{e}\tau_{\text{had}}$, $\tau_{\mu}\tau_{\text{had}}$, and $\tau_{\text{had}}\tau_{\text{had}}$ final
states. The dashed line shows the median expected limit under the
background-only hypothesis, and the green and yellow bands contain 68\% and
95\% of the expected limits, respectively. The median expected limits for the $\tau_{\text{had}}\tau_{\text{had}}$ and $\tau_{\text{lep}}\tau_{\text{had}}$
channels are shown as well. The Run-2 expected upper limits are compared with
those obtained in Ref.~\cite{HDBS-2018-46}.}
\label{fig:cross_section_limits}
\end{figure}

The observed and expected 95\% CL limits are shown in
Figure~\ref{fig:cross_section_limits}.
For Run~2, in the mass range 200--3000~\GeV, the observed limits for ggF vary from 200~fb at $m_{\phi}=200~\GeV$ to 0.8~fb at $m_{\phi}=3~\TeV$, while for $b$-associated production ($bb\phi$) they vary from 300~fb to 0.9~fb for the same mass values.
In the case of Run~3, the corresponding observed limits for ggF ($bb\phi$) vary from 300 (400)~fb at $m_{\phi}=200~\GeV$ to 2 (3)~fb at $m_{\phi}=3~\TeV$.
For $m_{\phi}=1~\TeV$, the observed (expected) limits on the production cross
section times the branching fraction of $\phi\to\tau\tau$ at $\sqrt{s}= 13~\TeV$ are 1.4 (2.8)~fb for ggF, and 1.0 (1.6)~fb for $bb\phi$.
For the same boson mass value, the observed (expected) limits at $\sqrt{s}= 13.6~\TeV$ are 5.7 (5.0)~fb for ggF, and 5.1 (3.4)~fb for $bb\phi$.
For $\sqrt{s}=13~\TeV$ data, the smallest local $p_0$ values correspond to significances of $2.1\sigma$ for both ggF and $bb\phi$ production, at $m_{\phi}=300~\GeV$ and $m_{\phi}=350~\GeV$, respectively.
In the case of  $\sqrt{s}=13.6~\TeV$ data, the smallest local $p_0$ values correspond to significances of $0.7\sigma$ and $1.3\sigma$ for ggF and $bb\phi$ production, respectively, both at $m_{\phi}=350~\GeV$.
Compared with the analysis in Ref.~\cite{HDBS-2018-46}, this analysis extends the range of search from 2.5~\TeV to 3~\TeV. On the same Run~2 data sample, the average sensitivity improvement is close to 20\% for the expected limits at 95\% CL, mainly due to the improvements in the reconstruction and identification of  \tauhadvis{} candidates and $b$-jets. These are the first upper limits on the production of heavy neutral spin-0 resonances decaying into $\tau$-lepton pairs obtained using proton--proton collision data at $\sqrt{s}=13.6~\TeV$ for resonances in the mass range between 200~\GeV{} and 3~\TeV{}.

\subsection{Interpretation in MSSM benchmark scenarios}
\label{sec:mssm_interpretation}

The Run-2 and Run-3 results are combined and interpreted in the \mhsc{} benchmark scenario
of the MSSM\@. The two independent parameters varied in the interpretation are  $m_A$ and \tanbeta{},
while the values of the remaining SUSY input parameters are determined according to Ref.~\cite{Bahl:2018zmf}.

In the \mhsc{} benchmark scenario, the predicted
intrinsic widths of the heavy neutral Higgs bosons
are typically below 3\% of their masses over the
parameter space relevant to this search, and are
small compared with the experimental resolution
of the \mttot{} distribution.
For each point in the parameter space, the contributions
from the $H$ and $A$ bosons and from both production
mechanisms are included with their predicted cross
sections, branching fractions, and masses.
The Higgs-boson total widths enter the predicted
branching fractions, but the line shape of the
resonances is not adjusted to reproduce the
width predicted at each parameter point.

\begin{figure}[tbp]
\centering
\includegraphics[width=0.6\textwidth]{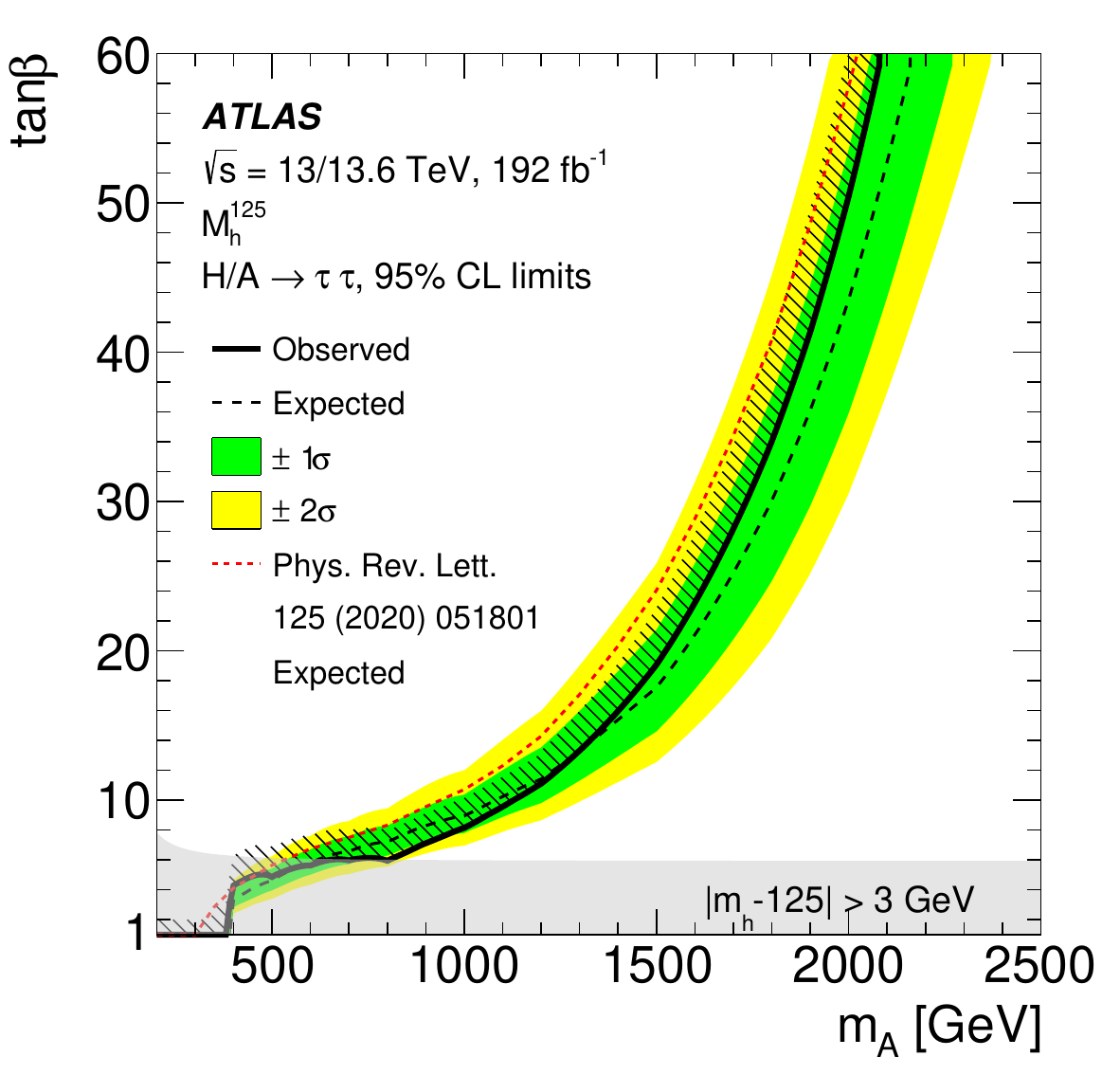}

\hfill
\caption{Observed and expected 95\% CL exclusion contours in the
$m_A$--$\tan\beta$ plane for the  $M_{h}^{\text{125}}$ MSSM benchmark scenario, obtained from the
combination of the Run-2 and Run-3 data sets. The black dashed line denotes the
median expected exclusion, and the green and yellow bands contain 68\% and
95\% of the expected limits, respectively. The red dashed line represents the median expected exclusion from Ref.~\cite{HDBS-2018-46}.
The region above the solid black line (indicated by hatched lines) is excluded at 95\% CL\@. The region where the predicted mass of the $h$ boson satisfies the condition $|m_{h} - 125~\GeV| > 3~\GeV$ is shaded in gray.
}
\label{fig:mssm_limits}
\end{figure}

The relative signal yields in the two data-taking periods account for the
different center-of-mass energies and integrated luminosities.
The observed and expected limits are shown in Figure~\ref{fig:mssm_limits}. In the \mhsc{} scenario, values of \tanbeta{} above 8
are excluded at $m_A=\,1~\TeV$, while values
above 19 (50) are excluded at $m_A=\,1.5~\TeV$ ($m_A=\,2~\TeV$), at 95\% CL\@.
The observed exclusion is compatible with the expectation under the
background-only hypothesis.
The detailed shape of the contours depends on the opening of additional Higgs-boson
decay modes and on the predicted mass splitting between the $H$ and $A$
bosons.
In particular, the feature near the $A\to t\bar t$ threshold reflects the rapid
change in the branching fraction to $\tau$-lepton pairs at low \tanbeta{}.

The combined Run-2 and Run-3 results are also interpreted in four
additional MSSM benchmark scenarios, presented in
Appendix~\ref{sec:app_add_mssm}.
Furthermore, limits are set on the production of heavy neutral Higgs
bosons decaying into pairs of scalar $\tau$-leptons,
$H/A\to\tilde\tau\tilde\tau$, as described in
Appendix~\ref{sec:app_AH_staustau}.


\FloatBarrier

%
\section{Conclusions}
\label{sec:conclusions}

A search for heavy neutral Higgs bosons decaying into a pair of $\tau$-leptons
is performed using proton--proton collision data recorded with the ATLAS
detector at the LHC during Run~2 and Run~3.  The Run-2 data correspond to an
integrated luminosity of \lumirangetwo{} at a center-of-mass energy of
$\sqrt{s}=13~\TeV$, while the Run-3 data correspond to \lumirangethree{} at
$\sqrt{s}=13.6~\TeV$.  The $\ehad$, $\muhad$, and $\hadhad$
final states are analyzed, with events separated into $b$-tag and $b$-veto
categories to enhance the sensitivity to Higgs-boson production in association
with $b$-quarks and through gluon--gluon fusion, respectively.

The observed \mttot{} distributions are consistent with the Standard Model
background predictions, and no significant excess is observed.  Upper limits
at the 95\% confidence level are set on the production cross section of a
narrow-width neutral spin-0 resonance multiplied by its branching fraction into
$\tau$-lepton pairs.  The limits are derived for resonance masses between
200~\GeV{} and 3~\TeV{} and separately for gluon--gluon fusion and
$bb\phi$ production. In this mass range, for the $\sqrt{s}=13~\TeV$ data the observed limits vary from 200~fb (300~fb) at $m_{\phi}$=200~\GeV
to 0.8~fb (0.9~fb)  at $m_{\phi}$=3000~\GeV for gluon--gluon fusion ($bb\phi$ production).
In the same mass range, for $\sqrt{s}=13.6~\TeV$ data the corresponding observed limits vary between 300~fb (400~fb)
for $m_{\phi}$=200~\GeV and 2~fb (3~fb) for $m_{\phi}$=3000~\GeV for gluon--gluon fusion ($bb\phi$ production). These are the first upper limits on the production of heavy neutral spin-0 resonances decaying into $\tau$-lepton pairs obtained using proton--proton collision data at $\sqrt{s}=13.6~\TeV$ for resonance in the mass range between 200~\GeV{} and 3~\TeV{}.
For $\sqrt{s}=13~\TeV$ data, the largest local significance is of $2.1\sigma$ for both ggF and $bb\phi$ production, at $m_{\phi}=300~\GeV$ and $m_{\phi}=350~\GeV$, respectively. In the case of  $\sqrt{s}=13.6~\TeV$ data, the largest local significances are $0.7\sigma$ and $1.3\sigma$ for ggF and $bb\phi$ production, respectively, both at $m_{\phi}=350~\GeV$.

The Run-2 and Run-3 data are combined to interpret the results in the MSSM \mhsc{} scenario.
Values of \tanbeta{} above 8 are
excluded at $m_A=\,1~\TeV$, and values above 19 are excluded at
$m_A=1.5~\TeV$ at the 95\% confidence level. Compared with previous ATLAS and CMS searches,
the present results improve the observed exclusion limits
at 95\% CL in the \mhsc{} scenario for $m_A > 550~\GeV$,
except near $m_A=700~\GeV$, where the limits are comparable
to those of the previous ATLAS search.
Values of $m_{A}$ up to approximately $2.1~\TeV$ are excluded for $\tanbeta{}=60$.
Relative to the previous ATLAS result~\cite{HDBS-2018-46}, the expected 95\% CL upper
limits for the \mhsc{} becnhmark scenario improve as a function of $m_A$:
the upper limits decrease from $\tan\beta >  11$ to $\tan\beta >  9$ for $m_A=\,1~\TeV$  and from $\tan\beta >  58$ to $\tan\beta >  43$ for $m_A=\,2~\TeV$, respectively.
This improvement results mainly from the addition of the Run~3 data and the use of
updated reconstruction and identification algorithms.
%
%


%
%
%
%
%
\section*{Acknowledgements}
%

%

%
%

%
%

We thank CERN for the very successful operation of the LHC and its injectors, as well as the support staff at
CERN and at our institutions worldwide without whom ATLAS could not be operated efficiently.

The crucial computing support from all WLCG partners is acknowledged gratefully, in particular from CERN, the ATLAS Tier-1 facilities at TRIUMF/SFU (Canada), NDGF (Denmark, Norway, Sweden), CC-IN2P3 (France), KIT/GridKA (Germany), INFN-CNAF (Italy), NL-T1 (Netherlands), PIC (Spain), RAL (UK) and BNL (USA), the Tier-2 facilities worldwide and large non-WLCG resource providers. Major contributors of computing resources are listed in Ref.~\cite{ATL-SOFT-PUB-2026-001}.

We gratefully acknowledge the support of ANPCyT, Argentina; YerPhI, Armenia; ARC, Australia; BMWFW and FWF, Austria; ANAS, Azerbaijan; CNPq and FAPESP, Brazil; NSERC, NRC and CFI, Canada; CERN; ANID, Chile; CAS, MOST, NSFC and FRFCU, China; Minciencias, Colombia; MEYS CR, Czech Republic; DNRF and DNSRC, Denmark; IN2P3-CNRS and CEA-DRF/IRFU, France; SRNSFG, Georgia; BMFTR, HGF and MPG, Germany; GSRI, Greece; RGC and Hong Kong SAR, China; ICHEP and Academy of Sciences and Humanities, Israel; INFN, Italy; MEXT and JSPS, Japan; CNRST, Morocco; NWO, Netherlands; RCN, Norway; MNiSW, Poland; FCT, Portugal; MNE/IFA, Romania; MSTDI, Serbia; MSSR, Slovakia; ARIS and MVZI, Slovenia; DSI/NRF, South Africa; MICIU/AEI, Spain; SRC and Wallenberg Foundation, Sweden; SERI, SNSF and Cantons of Bern and Geneva, Switzerland; NSTC, Taipei; TENMAK, T\"urkiye; STFC/UKRI, United Kingdom; DOE and NSF, United States of America.

Individual groups and members have received support from BCKDF, CANARIE, CRC and DRAC, Canada; CERN-CZ and PRIMUS, Czech Republic; COST, ERC, ERDF, Horizon 2020 and Marie Sk{\l}odowska-Curie Actions, European Union; Investissements d'Avenir Labex, Investissements d'Avenir Idex and ANR, France; DFG and AvH Foundation, Germany; Herakleitos, Thales and Aristeia programmes co-financed by EU-ESF and the Greek NSRF, Greece; BSF-NSF and MINERVA, Israel; NCN and NAWA, Poland; La Caixa Banking Foundation, CERCA and AGAUR programs from Generalitat de Catalunya and PROMETEO and GenT Programmes Generalitat Valenciana, Spain; G\"{o}ran Gustafssons Stiftelse, Sweden; The Royal Society and Leverhulme Trust, United Kingdom; Eric and Wendy Schmidt Fund for Strategic Innovation, United States of America.

In addition, individual members wish to acknowledge support from Chile: Agencia Nacional de Investigaci\'on y Desarrollo (ECOS 250025, FONDECYT 1230812, FONDECYT 1230987, FONDECYT 1240721, FONDECYT 1240864, FONDECYT 3240661); China: Fundamental Research Funds for the Central Universities (010-63263105), Chinese Ministry of Science and Technology (MOST-2023YFA1605700), National Natural Science Foundation of China (NSFC-W2543003, NSFC-W2543005); Czech Republic: Czech Science Foundation (GACR - 24-11373S), Ministry of Education Youth and Sports (ERC-CZ-LL2327, FORTE CZ.02.01.01/00/22\_008/0004632); EU: H2020 European Research Council (ERC - 101002463); European Union: European Research Council (BARD No. 101116429, ERC - 101219398, ERC 101089007), European Regional Development Fund (HE COFUND GA No.101081355, ERDF), Marie Sklodowska-Curie Actions (GAP-101168829); France: Agence Nationale de la Recherche (ANR-22-EDIR-0002, ANR-24-CE31-0504-01); China: Research Grants Council (GRF); Italy: Istituto Nazionale di Fisica Nucleare (LHC-MIUR - 28003/2025), Ministero dell'Università e della Ricerca (SOE2024\_0000023); Japan: Japan Society for the Promotion of Science (JSPS KAKENHI  JP25H0063, JSPS KAKENHI JP22H04944, JSPS KAKENHI JP24K23939, JSPS KAKENHI JP24KK0251, JSPS KAKENHI JP25H00650, JSPS KAKENHI JP25H01291, JSPS KAKENHI JP25K01011, JSPS KAKENHI JP25K01023, JSPS KAKENHI JP25KK0047); Netherlands: Netherlands Organisation for Scientific Research (NWO-GYBJE60164); Poland: Polish National Agency for Academic Exchange (BPN/ULM/2025/1/00241/DEC/I), Polish National Science Centre (NCN OPUS 2023/51/B/ST2/02507, NCN OPUS nr 2022/47/B/ST2/03059, UMO-2019/34/E/ST2/00393, UMO-2021/42/E/ST2/00350, UMO-2022/47/O/ST2/00148, UMO-2023/49/B/ST2/04085, UMO-2023/51/B/ST2/00920, UMO-2024/53/N/ST2/00869); Spain: Agència de Gestió d'Ajuts Universitaris i de Recerca. (AGAUR - 2023 BP 00141), Ministry of Science and Innovation (RYC2019-028510-I, RYC2020-030254-I, RYC2021-031273-I, RYC2022-038164-I); Sweden: Carl Trygger Foundation (CTS 22:2312), Swedish Research Council (VR 2021-03651, VR 2022-03845, VR 2022-04683, VR 2023-03403, VR 2023-04654, VR 2024-05311, VR 2024-05451, VR 2025-05940), Knut and Alice Wallenberg Foundation (KAW 2023.0366); United Kingdom: Royal Society (NIF-R1-231091); United States of America: U.S. Department of Energy (ECA DE-AC02-76SF00515), John Templeton Foundation (John Templeton Foundation 63206), Neubauer Family Foundation.

%
%


%
\clearpage
\appendix
\part*{Appendix}
\addcontentsline{toc}{part}{Appendix}

\section{Additional MSSM Interpretations}
\label{sec:app_add_mssm}

In addition to the interpretation in the \mhsc{} benchmark scenario of the MSSM,
presented in Section~\ref{sec:mssm_interpretation}, four alternative benchmark
scenarios are considered~\cite{Bahl:2018zmf,Bahl:2019ago}. These are the
\mhsc{$(\mathrm{alignment})$} scenario, with alignment without decoupling;
the \mhsc{$(\tilde\chi)$} and \mhsc{$(\tilde\tau)$} scenarios, featuring light
electroweakinos and scalar $\tau$-leptons (staus), respectively; and the
$M_{h}^{125}$(EFT) scenario. In the scenarios with light supersymmetric
particles, additional decays of the heavy Higgs bosons can reduce the branching
fraction for $H/A\to\tau\tau$. The alignment scenario permits the lighter
Higgs boson to have approximately SM-like couplings without requiring the
additional Higgs bosons to be in the decoupling regime. In the
$M_{h}^{125}$(EFT) scenario, the SUSY mass scale is adjusted for each
$(m_A,\tanbeta)$ point to obtain a prediction for $m_h$ near 125~\GeV{}
where possible. Large logarithmic corrections associated with the high SUSY
mass scale are resummed using an effective field theory approach~\cite{Bahl:2019ago}.

\begin{figure}[!tbhp]
\centering
\subfloat[]{
\includegraphics[width=0.47\textwidth]{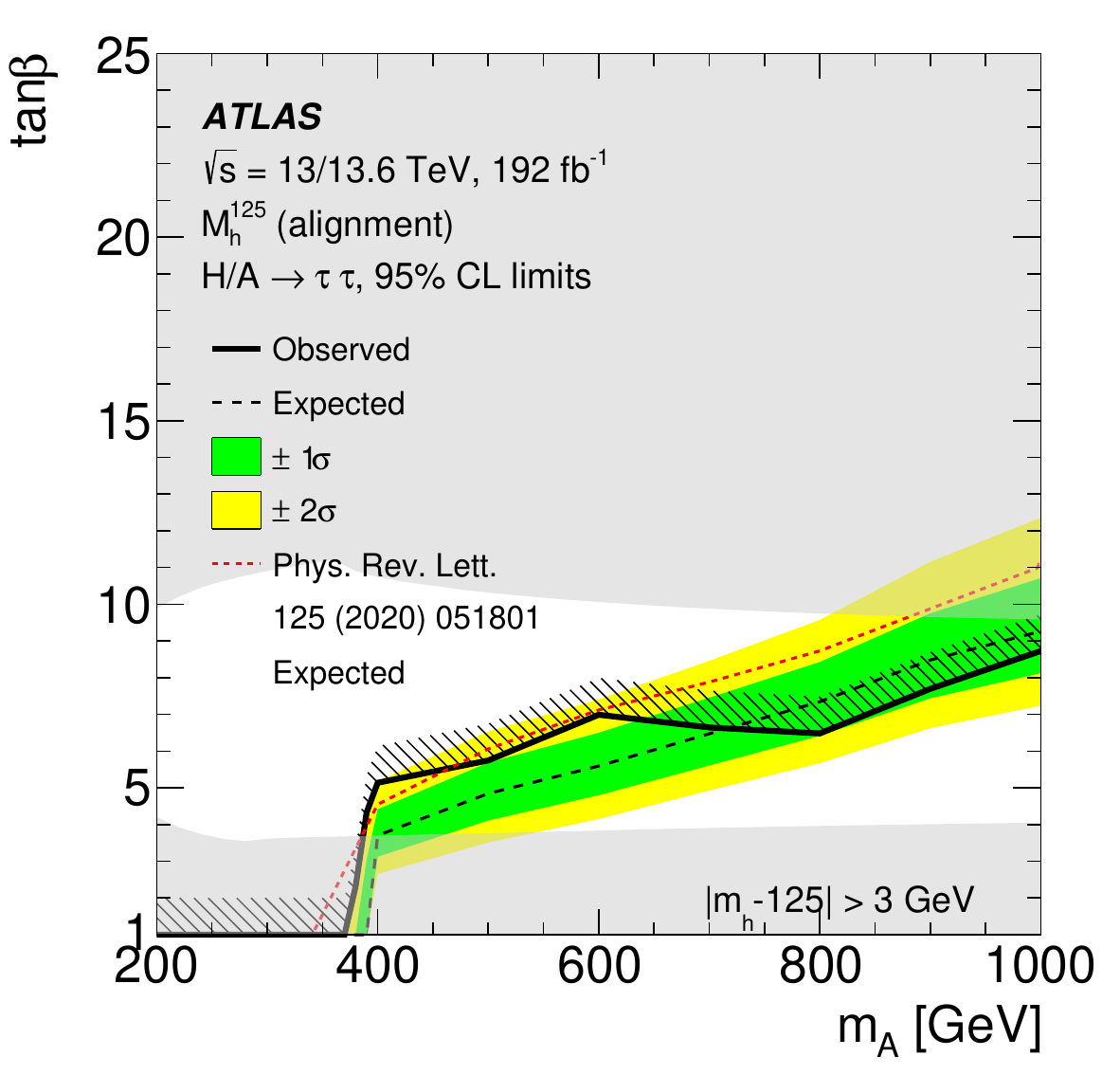}
\label{fig:mssm_alignment}}
\hfill
\subfloat[]{
\includegraphics[width=0.47\textwidth]{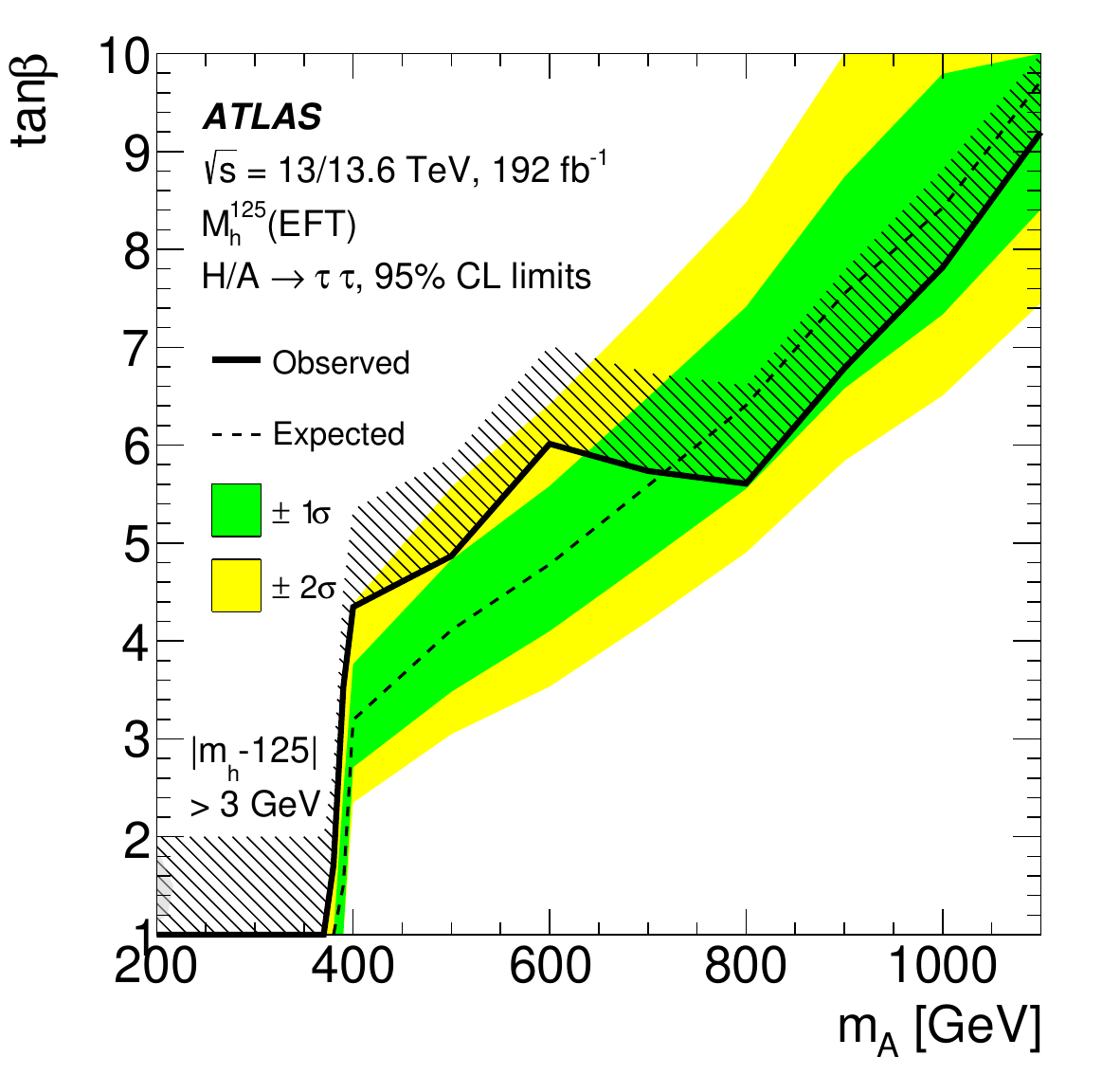}
\label{fig:mssm_eft}}
\\
\subfloat[]{
\includegraphics[width=0.47\textwidth]{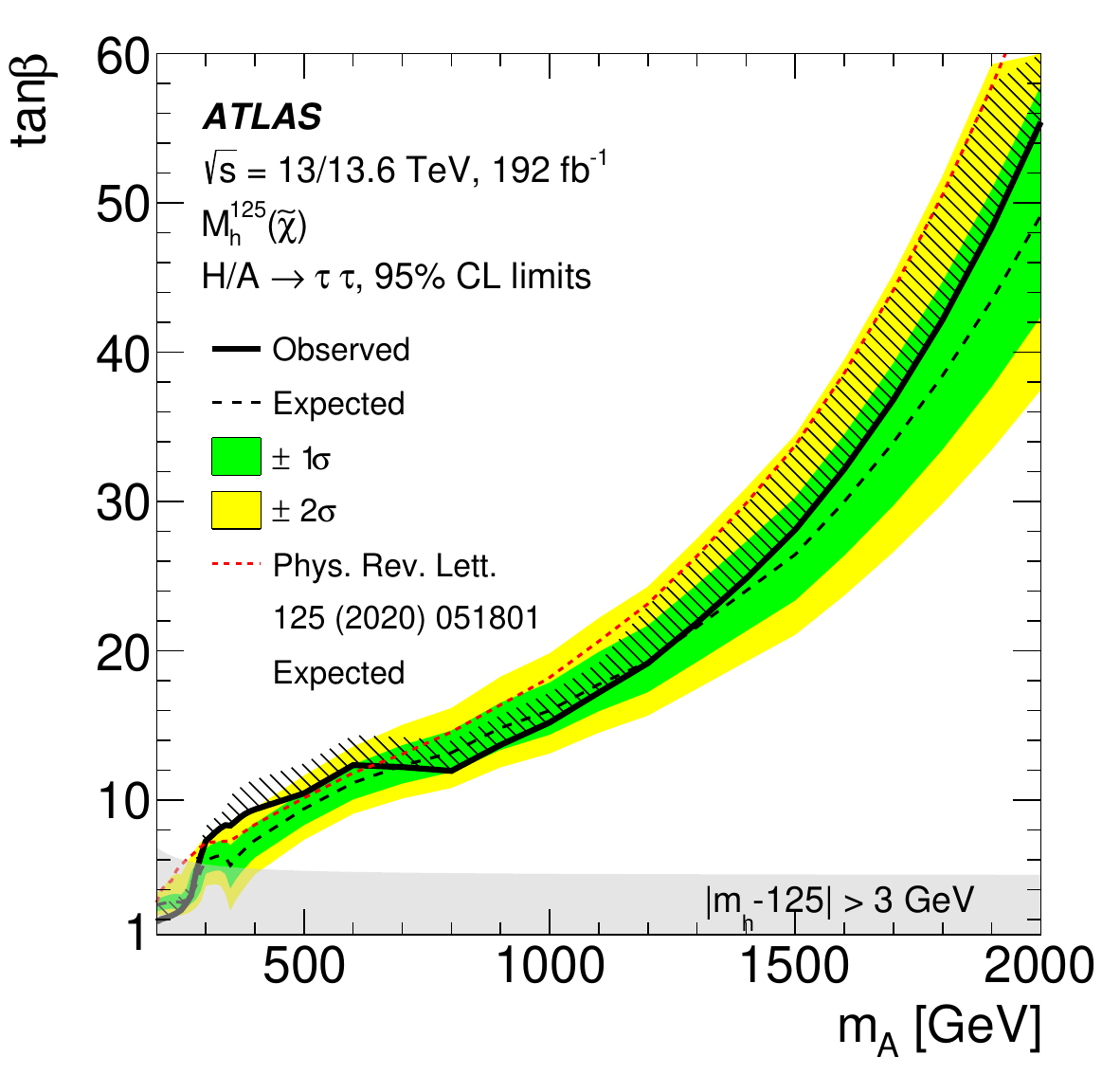}
\label{fig:mssm_chi}}
\hfill
\subfloat[]{
\includegraphics[width=0.47\textwidth]{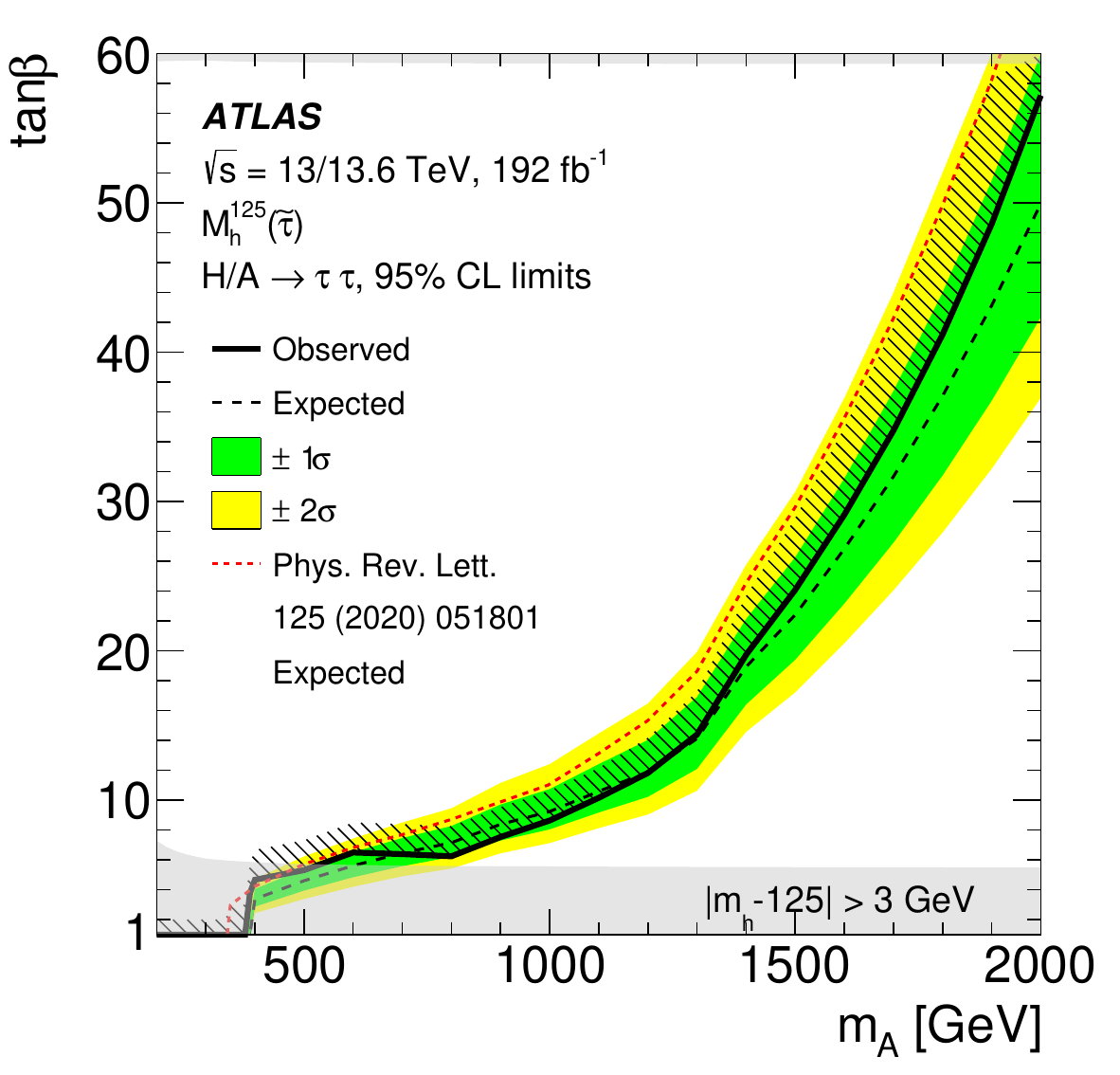}
\label{fig:mssm_stau}}
\caption{Observed and expected 95\% CL exclusion contours in the
$m_A$--$\tan\beta$ plane for four MSSM benchmark scenarios, obtained from
the combination of the Run-2 and Run-3 data sets:
(a)  $M_{h}^{\text{125}}${$(\mathrm{alignment})$},
(b) $M_{h}^{125}$(EFT),
(c)  $M_{h}^{\text{125}}${$(\tilde\chi)$}, and
(d)  $M_{h}^{\text{125}}${$(\tilde\tau)$}.
The solid black lines indicate the observed exclusions, and the dashed
lines show the median expected exclusions. The green and yellow bands
represent the $\pm1\sigma$ and $\pm2\sigma$ intervals of the expected
exclusions, respectively. The regions above the observed contours are
excluded at 95\% CL\@. The red dashed line represents the median expected exclusion from Ref.~\cite{HDBS-2018-46}.
The region where the predicted mass of the $h$ boson
satisfies the condition $|m_{h} - 125~\GeV| > 3~\GeV$ is shaded in gray.}
\label{fig:app_mssm_limits}
\end{figure}

The observed and expected 95\% CL exclusion contours in the
$m_A$--\tanbeta{} plane, obtained from the combination of the Run-2 and Run-3
data sets, are shown in Figure~\ref{fig:app_mssm_limits} for these four
scenarios. For each point in the parameter space, the contributions from the $H$ and $A$
bosons and from both ggF and $bbA/H$ production mechanisms are included with their predicted
cross sections and branching fractions.
The relative signal yields in the two data-taking periods account for the
different center-of-mass energies and integrated luminosities.

\section{Interpretation for $A/H\to \tilde{\tau}\tilde{\tau}$ decay}
\label{sec:app_AH_staustau}

The results of the search for $H/A\to\tau\tau$ are also used to constrain
the production of heavy neutral Higgs bosons decaying into pairs of staus,
$H/A\to\tilde\tau\tilde\tau$.
Such decays can have appreciable branching fractions in MSSM scenarios with
light staus~\cite{Bahl:2018zmf,Gori:2018pmk} and provide a complementary
probe to searches for direct stau production. In the signal model considered
here, each stau decays into a $\tau$-lepton and the lightest neutralino,
$\tilde\tau\to\tau\tilde\chi_1$. The resulting final state contains two
$\tau$-leptons and additional missing transverse momentum carried by the
neutralinos, in addition to neutrinos from the $\tau$-lepton decays. Its
kinematics therefore differ from those of the direct $H/A\to\tau\tau$ decay.
This interpretation considers the $bbA/H$ production mode in the \hadhad{}
channel.

Dedicated signal samples for $bbA/H$ production are generated at leading order in QCD with
\MGNLO{}~\cite{Alwall:2014hca}, interfaced to \PYTHIA[8]~\cite{Sjostrand:2014zea}
for parton showering and hadronization.
No additional partons are included in the matrix-element
calculation, and additional QCD radiation is modeled by
the parton shower.
The generated hard-scattering
processes are followed by decays of the heavy Higgs
bosons into stau pairs. Specifically, the following decays are considered:
$H\to\tilde\tau_1^+\tilde\tau_1^-$,
$H\to\tilde\tau_1\tilde\tau_2$, and
$A\to\tilde\tau_1\tilde\tau_2$.
The two heavy Higgs bosons are assumed to be mass-degenerate, $m_H=m_A$.
Mass hypotheses with $m_A$ between 0.8 and 3~\TeV{} are considered.

The model used to generate the signal samples assumes the following simplifications:
the staus are mass-degenerate, with
$m_{\tilde\tau_1}=m_{\tilde\tau_2}=350~\GeV$, the absence of left--right stau mixing,
and a lightest-neutralino mass of $m_{\tilde\chi_1^0}=180~\GeV$.
Both stau states are assumed to decay exclusively through
$\tilde\tau_{1,2}\to\tau\tilde\chi_1$, with a branching
fraction of 100\%. The mass choices are motivated by the
slepton and bino mass parameters of the \lstau{} benchmark
scenario~\cite{Bahl:2018zmf}. %
The fixed, degenerate stau masses and
absence of stau mixing are simplifying assumptions of the simulated signal
model, and they do not reproduce the full stau spectrum of that benchmark.

\begin{figure}[tbhp]
\centering
\subfloat[]{
\includegraphics[width=0.45\textwidth]{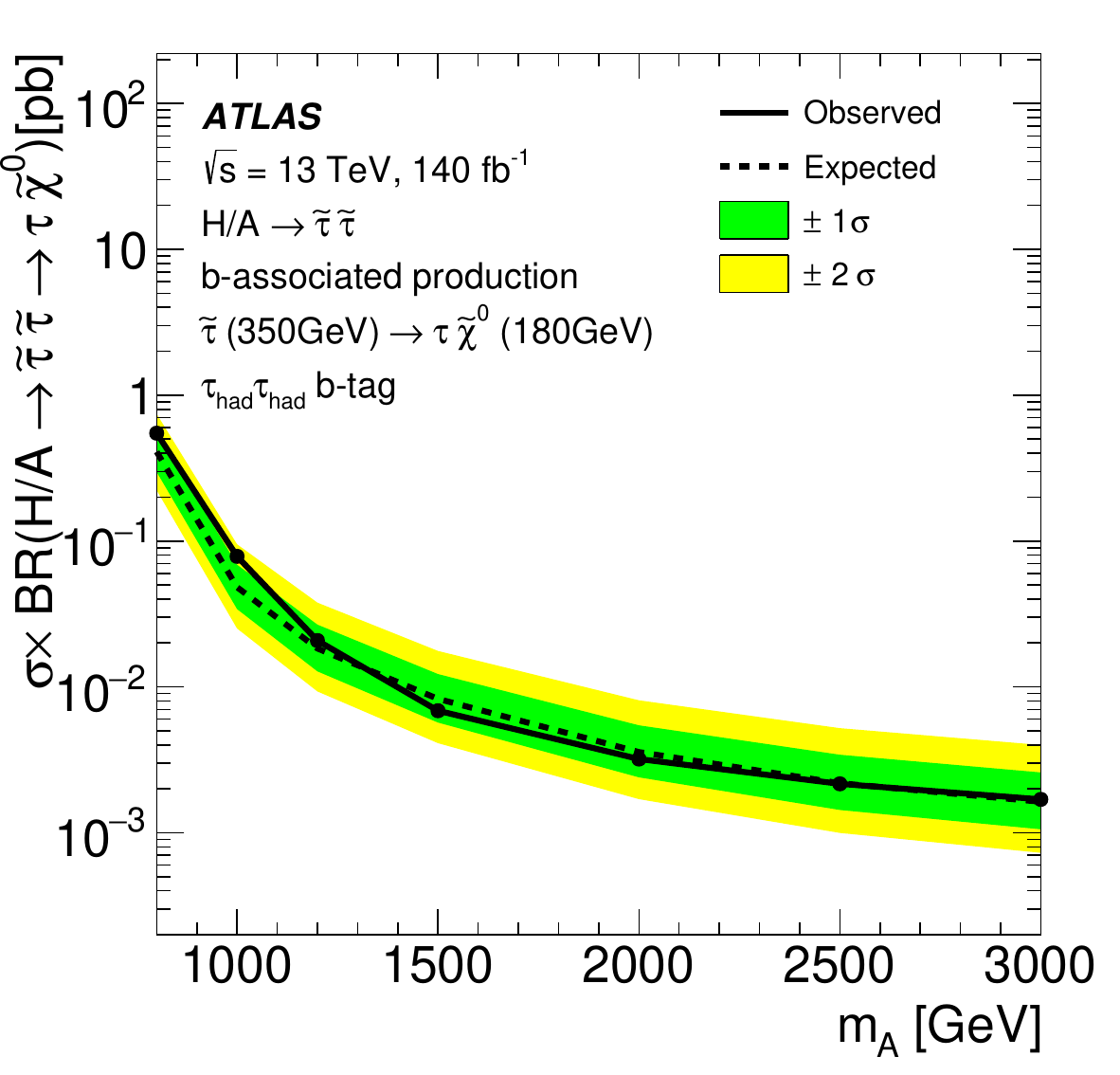}
\label{fig:mssm_staustau1}}
\hfill
\subfloat[]{
\includegraphics[width=0.45\textwidth]{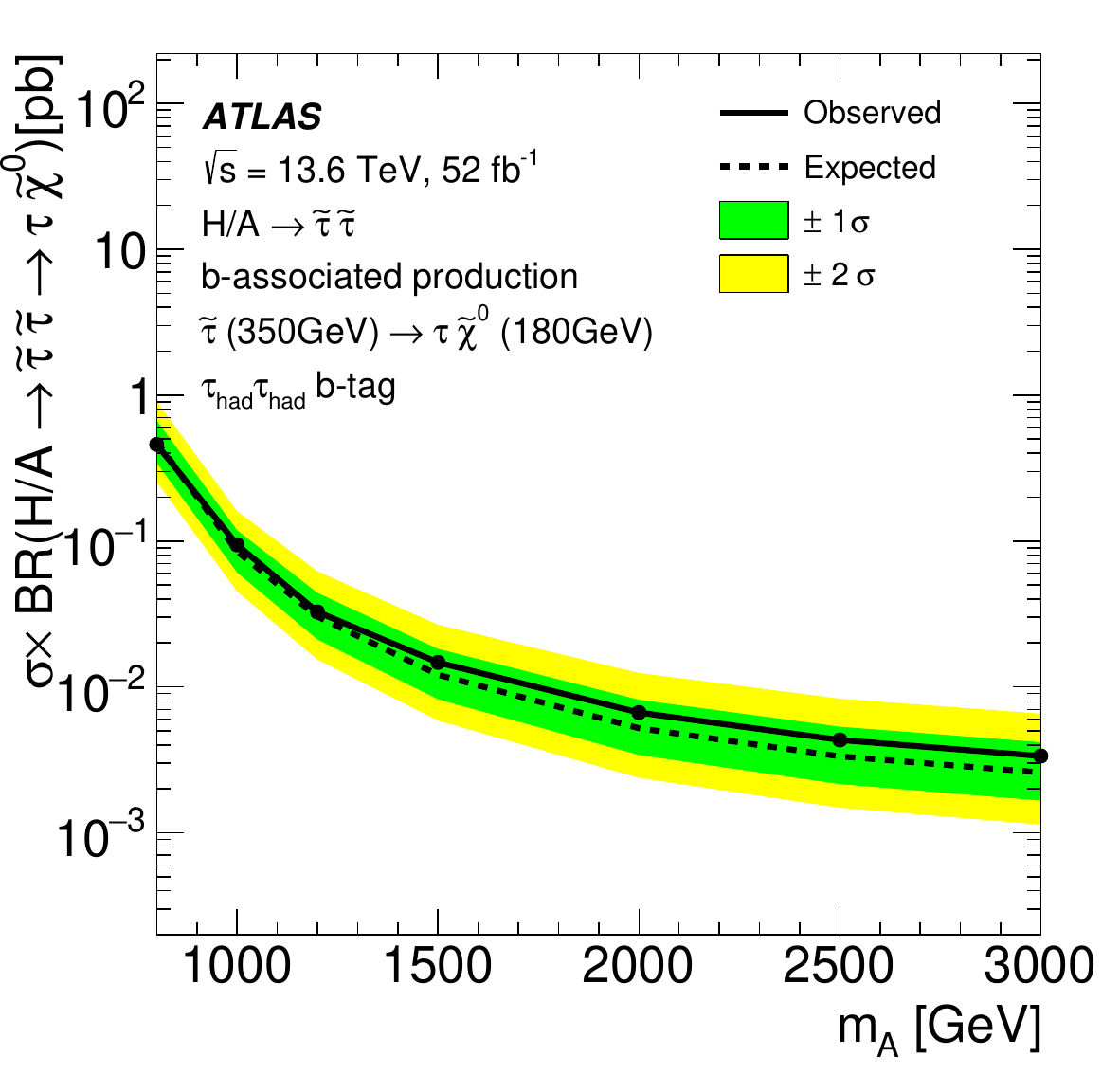}
\label{fig:mssm_staustau2}}
\caption{Observed and expected 95\% CL upper limits on the $bbA/H$
production cross section times the branching fraction for the generated
$H/A\to\tilde\tau\tilde\tau$ decays, with each stau decaying into a
$\tau$-lepton and a $\tilde\chi_1^0$ neutralino. The limits are obtained
in the  $\tau_{\text{had}}\tau_{\text{had}}$ channel for (a) Run~2 data at $\sqrt{s}=13~\TeV{}$
and (b) Run~3 data at $\sqrt{s}=13.6~\TeV{}$.}
\label{fig:app_staustau_limits}
\end{figure}

Figure~\ref{fig:app_staustau_limits} presents the observed and expected
95\% CL upper limits on the $bbA/H$ production cross section times the
branching fraction for the generated $H/A\to\tilde\tau\tilde\tau$ decays.
The results are shown separately for $\sqrt{s}=\,13~\TeV$ and $\sqrt{s}=\,13.6~\TeV{}$,
respectively.

%

%
%

%
%
\printbibliography
\clearpage
 
\begin{flushleft}
\hypersetup{urlcolor=black}
{\Large The ATLAS Collaboration}

\bigskip

\AtlasOrcid[0000-0002-6665-4934]{G.~Aad}$^\textrm{\scriptsize 102}$,
\AtlasOrcid[0000-0001-7616-1554]{E.~Aakvaag}$^\textrm{\scriptsize 18}$,
\AtlasOrcid[0000-0002-5888-2734]{B.~Abbott}$^\textrm{\scriptsize 121}$,
\AtlasOrcid[0000-0002-0287-5869]{S.~Abdelhameed}$^\textrm{\scriptsize 83b}$,
\AtlasOrcid[0000-0002-1002-1652]{K.~Abeling}$^\textrm{\scriptsize 54}$,
\AtlasOrcid[0000-0001-5763-2760]{N.J.~Abicht}$^\textrm{\scriptsize 48}$,
\AtlasOrcid[0000-0002-8496-9294]{S.H.~Abidi}$^\textrm{\scriptsize 30}$,
\AtlasOrcid[0009-0003-6578-220X]{M.~Aboelela}$^\textrm{\scriptsize 44}$,
\AtlasOrcid[0000-0002-9987-2292]{A.~Aboulhorma}$^\textrm{\scriptsize 36e}$,
\AtlasOrcid[0000-0001-5329-6640]{H.~Abramowicz}$^\textrm{\scriptsize 154}$
% ...
\bigskip
\\

% ...
$^{18}$Department for Physics and Technology, University of Bergen, Bergen; Norway.\\
% ...
$^{30}$Physics Department, Brookhaven National Laboratory, Upton NY; United States of America.\\
% ...
$^{36}$$^{(a)}$Facult\'e des Sciences Ain Chock, Universit\'e Hassan II de Casablanca;$^{(b)}$Facult\'{e} des Sciences, Universit\'{e} Ibn-Tofail, K\'{e}nitra;$^{(c)}$Facult\'e des Sciences Semlalia, Universit\'e Cadi Ayyad, LPHEA-Marrakech;$^{(d)}$LPMR, Facult\'e des Sciences, Universit\'e Mohamed Premier, Oujda;$^{(e)}$Facult\'e des sciences, Universit\'e Mohammed V, Rabat;$^{(f)}$Institute of Applied Physics, Mohammed VI Polytechnic University, Ben Guerir; Morocco.\\
% ...
$^{44}$Physics Department, Southern Methodist University, Dallas TX; United States of America.\\
% ...
$^{48}$Fakult\"{a}t Physik, Technische Universit{\"a}t Dortmund, Dortmund; Germany.\\
% ...
$^{54}$II. Physikalisches Institut, Georg-August-Universit\"{a}t G\"ottingen, G\"ottingen; Germany.\\
% ...
$^{83}$$^{(a)}$Khalifa University of Science and Technology, Abu Dhabi;$^{(b)}$New York University Abu Dhabi, Abu Dhabi;$^{(c)}$United Arab Emirates University, Al Ain;$^{(d)}$University of Sharjah, Sharjah; United Arab Emirates.\\
% ...
$^{102}$CPPM, Aix-Marseille Universit\'e, CNRS/IN2P3, Marseille; France.\\
% ...
$^{121}$Homer L. Dodge Department of Physics and Astronomy, University of Oklahoma, Norman OK; United States of America.\\
% ...
$^{154}$Raymond and Beverly Sackler School of Physics and Astronomy, Tel Aviv University, Tel Aviv; Israel.\\
% ...
$^{a}$ Also at Affiliated with an institute formerly covered by a cooperation agreement with CERN.\\
$^{b}$ Also at An-Najah National University, Nablus; Palestine.\\
$^{c}$ Also at Borough of Manhattan Community College, City University of New York, New York NY; United States of America.\\
$^{d}$ Also at Center for Interdisciplinary Research and Innovation (CIRI-AUTH), Thessaloniki; Greece.\\
$^{e}$ Also at Centre of Physics of the Universities of Minho and Porto (CF-UM-UP); Portugal.\\
$^{f}$ Also at CERN, Geneva; Switzerland.\\
% ...

\end{flushleft}


%

%
%

%

%
%
%
%

\end{document}